\documentclass[aps,prl,twocolumn,amsfonts,amssymb,amsmath,showpacs,
floatfix,nofootinbib,citesort]{revtex4-2}
\usepackage{mathrsfs}
\usepackage{amsfonts}
\usepackage{amstext}
\usepackage{amsmath}
\usepackage{enumitem}
\usepackage{bm}
\usepackage{CJK}
\usepackage{bbm}
\usepackage[dvips]{graphicx}
\def\qed{\leavevmode\unskip\penalty9999 \hbox{}\nobreak\hfill
    \quad\hbox{\leavevmode  \hbox to.77778em{%
            \hfil\vrule   \vbox to.675em%
            {\hrule width.6em\vfil\hrule}\vrule\hfil}}
    \par\vskip3pt}
\usepackage[T1]{fontenc}
\usepackage{lmodern}
\usepackage{amssymb}
\usepackage{graphicx}
\usepackage{graphics}
\usepackage{amsmath}
\usepackage{booktabs}
\usepackage{amsthm}
\usepackage{color}
\usepackage{dsfont}
\usepackage{float}
\usepackage{tikz}
\usepackage{textcomp}
\usepackage{xr-hyper}
\definecolor{darkred}  {rgb}{0.5,0,0}
\definecolor{darkblue} {rgb}{0,0,0.5}
\definecolor{darkgreen}{rgb}{0,0.5,0}
\usepackage{hyperref}
\hypersetup{
    pdftitle = {QRT Proposal},
    pdfauthor = {},
    colorlinks = true,
    urlcolor  = blue,         
    linkcolor = red,     
    citecolor = blue,    
    filecolor = darkred       
}
\usepackage{mathtools}

\theoremstyle{definition}
\newtheorem{theorem}{Theorem}

\newtheorem{lemma}{Lemma}
\newtheorem{cor}[theorem]{Corollary}

\newtheorem{pro}{Proposition}

\newcommand{\bea}{\begin{eqnarray}}
    \newcommand{\eea}{\end{eqnarray}}
\newcommand{\be}{\begin{equation}}
    \newcommand{\ee}{\end{equation}}
\newcommand{\ba}{\begin{equation}\begin{aligned}}
        \newcommand{\ea}{\end{aligned}\end{equation}}

\newcommand{\beax}{\begin{eqnarray*}}
    \newcommand{\eeax}{\end{eqnarray*}}
\newcommand{\bex}{\begin{equation*}}
    \newcommand{\eex}{\end{equation*}}

\newtheorem{proposition}{Proposition}
\theoremstyle{remark}
\newtheorem{remark}{Remark}

\def\be{\begin{equation}}
    \def\ee{\end{equation}}

\DeclareMathOperator{\supp}{supp}

\newcommand{\mK}{\mathcal{K}}

\newcommand{\mS}{\mathcal{S}}

\newcommand{\rmi}{{\rm i}}

\newcommand{\tr}{{\rm Tr}}
\newcommand{\rIm}{{\rm Im}}
\newcommand{\rRe}{{\rm Re}}

\newcommand{\mD}{\mathcal D}

\tikzset{
    qnode/.style={
        circle,
        draw=black,
        fill=white,
        minimum size=8mm,
        inner sep=0pt,
        font=\small
    },
    gedge/.style={
        draw=black!55,
        line width=0.8pt
    },
    inactive/.style={
        draw=black!18,
        line width=0.8pt
    },
    treeedge/.style={
        draw=blue!70!black,
        line width=1.3pt
    },
    extraedge/.style={
        draw=orange!85!black,
        line width=1.2pt,
        dash pattern=on 2pt off 1.6pt
    },
    paneltitle/.style={
        font=\small
    }
}

\DeclareTextSymbol{\DJ}{T1}{208}

\begin{document}

\preprint{APS/123-QED}
\begin{CJK*}{GB}{gbsn}
    \title{Sufficiency and Limits of Bargmann-Invariant Tests for Set Imaginarity\\}
    \author{Yuqin Wang$^{1}$}
     \author{Yu Guo$^{1,2}$}
    \email{guoyu3@aliyun.com}

    \affiliation{$^{1}$School of Mathematical Sciences, Inner Mongolia University, Hohhot, Inner Mongolia 010021, People's Republic of China}
    \affiliation{$^{2}$Inner Mongolia Key Laboratory of Mathematical Modeling and Scientific Computing, Inner Mongolia University, Hohhot, Inner Mongolia 010021, People's Republic of China}

\begin{abstract}
Set imaginarity characterizes whether a family of quantum states can be made simultaneously real under a common unitary transformation, extending the resource theory of imaginarity to a basis-independent setting. Bargmann invariants provide a fundamental tool for detecting set imaginarity, but existing completeness results are essentially restricted to qubits. Here we determine when the reality of all Bargmann invariants (trace words) guarantees simultaneous realification. For pure-state families in dimension $d$, the optimal uniform detection length is $d+1$. For mixed-state families, the criterion is complete precisely for two states in dimensions $d\leq7$, three states in dimensions $d\leq5$, and four or more states in dimensions $d\leq3$. Beyond these regimes, we construct families with set imaginarity whose Bargmann invariants are real at every order. Completeness is restored whenever the real linear span of the states contains a Hermitian operator with a nondegenerate spectrum, a condition that holds generically. Under this condition, the optimal detection length for $d\geq3$ lies between $2d$ and $d^2$ and coincides with that for two states, independently of the family size.
\end{abstract}
\maketitle
\end{CJK*}


{\it Introduction---}
The complex structure of Hilbert space underlies quantum interference and geometric phases~\cite{Pancharatnam1956,Berry1984,MukundaSimon1993}. Its role as a resource has been formalized in the resource theory of quantum imaginarity~\cite{HickeyGour2018}, with operational applications in quantum information processing~\cite{Wu2021}. Recent work has further investigated channel imaginarity in Shor's order-finding algorithm~\cite{Ye2026Shor}.

More broadly, quantum resource theories have traditionally focused on individual states or channels, yet many intrinsically collective phenomena---such as quantum pseudorandomness~\cite{Ji2018,Kretschmer2021,Bansal2025prx}, quantum broadcasting~\cite{Barnum1996,Piani2008prl,Lostaglio2019prl,Marvian2019prl}, quantum non-Markovianity~\cite{Rivas2014rpp}, and multiparticle interference in linear multiports~\cite{Shchesnovich2015pra,Shchesnovich2018pra,Jones2020,Jones2023pra}---are naturally described by structured families of states rather than isolated ones. Resource theories of state sets are therefore formulated in a basis-independent manner, where the central question is whether a common reference basis exists for the entire set, as exemplified by set coherence~\cite{Designolle2021prl} and set imaginarity~\cite{MiyazakiMatsumoto2022}. For both notions, axiomatic frameworks for resource measures have recently been established, accompanied by several concrete quantifiers based on robustness, pairwise commutators, and Bargmann invariants~\cite{PanGuoWang2026scm,Guo2026pra}. Set coherence admits a simple characterization in terms of pairwise commutativity. In this letter, we focus on set imaginarity: although the imaginarity of an individual state is basis-dependent, a collection of states is set-imaginarity-free if and only if its constituent density operators can be made simultaneously real under a common unitary transformation; otherwise, it possesses set imaginarity~\cite{MiyazakiMatsumoto2022}.

To detect this basis-independent property, we employ Bargmann invariants, or multivariate traces~\cite{ChienWaldron2016,Oszmaniec2024,Fernandes2024,LiTan2025,LiWagnerZhang2026,Guo2026pra}. For a collection $\vec{\rho}=(\rho_1,\ldots,\rho_n)$ of density operators on $\mathbb C^d$, the $k$th-order Bargmann invariants are defined as
\bea
\Delta_{i_1\cdots i_k}(\vec{\rho})
=\tr(\rho_{i_1}\cdots\rho_{i_k}),
\label{eq:BI}
\eea
where repeated indices are allowed. These invariants are unchanged under simultaneous unitary transformations and can be accessed through cyclic interference tests~\cite{Oszmaniec2024,SimonovWagner2025}. Reversing the order of the factors yields their complex conjugates. Consequently, a nonzero imaginary part witnesses set imaginarity~\cite{Oszmaniec2024,Fernandes2024,LiTan2025}. Recent studies have further explored the structure and realizability of Bargmann invariants~\cite{ZhangXieLi2025,Xu2025}, as well as their applications to local-unitary equivalence, entanglement, noise dynamics, and quantum criticality~\cite{ZhangXieTao2025,Hu2026AQT}.

An important question, however, is whether the converse holds: \emph{does the reality of Bargmann invariants guarantee a common real representation?} For qubit collections, third-order Bargmann invariants provide a complete criterion~\cite{LiWagnerZhang2026}. In higher dimensions, third-order invariants alone are insufficient; for example, three ququart states may have exclusively real third-order invariants but a complex fourth-order invariant. One may naturally conjecture that Bargmann invariants of finite order suffice to detect set imaginarity~\cite{Guo2026pra}. This motivates two fundamental questions: whether the trace-word reality criterion is complete and, when it is, what the minimum uniform detection order is.

Here we establish when Bargmann-invariant reality tests can completely detect set imaginarity. For pure-state collections, the Gram-matrix characterization of projective unitary equivalence~\cite{ChienWaldron2016,Oszmaniec2024} provides a route to establishing completeness, as we show below. For mixed-state collections, however, the situation is substantially more subtle. Even the reality of all Bargmann invariants, regardless of their order, need not guarantee simultaneous realification, revealing a fundamental limitation of the criterion. We show that for mixed-state families of certain cardinalities in dimensions $d\leq 7$, finite-order Bargmann invariants suffice to detect set imaginarity. We further show that whenever the real linear span of the states contains a Hermitian operator with a nondegenerate spectrum, the trace-word reality criterion is complete in arbitrary dimensions. Remarkably, for $d\geq3$, the optimal detection length is independent of the family size and coincides with that of the two-state case.

Throughout this paper, $\mS(d)$ denotes the set of density operators on $\mathbb C^d$, and $r(A)$ denotes the rank of $A$. A trace word is $\tr[w(\vec{\rho})]$, where $w(\vec{\rho})=\rho_{i_1}\cdots\rho_{i_k}$ has length $k$. We define $L_{d,n}$ as the smallest nonnegative integer $L$ such that all $n$-state collections in $\mS(d)$ with real trace words of length at most $L$ are simultaneously realifiable, setting $L_{d,n}=\infty$ if no such $L$ exists. The corresponding optimal detection length restricted to collections whose real linear span contains a nondegenerate-spectrum matrix is denoted by $L_{d,n}^{\mathrm{nd}}$. We call the trace-word reality criterion \emph{complete} for a class of state collections if the reality of all trace words guarantees simultaneous realification; for fixed $d$ and $n$, this is equivalent to $L_{d,n}<\infty$.



{\it Main methods---}Our analysis draws on three complementary structural perspectives: cycle-phase constraints in Gram graphs, common antiunitary symmetries, and the UET--UECSM correspondence for pairs of Hermitian operators. Below, we briefly recall these tools to the extent needed for our arguments and the detailed proofs are given in the Supplemental Material~\cite{SM}.

By cyclicity of the trace and Hermiticity, the trace-word invariants satisfy $\Delta_{i_1\cdots i_k}=\Delta_{i_2\cdots i_ki_1}$ and $\Delta_{i_k\cdots i_1}=\overline{\Delta_{i_1\cdots i_k}}$, where the overline denotes complex conjugation. Thus, their reality can be tested using one representative from each equivalence class under cyclic permutations and reversal. For a pure-state collection $\vec{\rho}=(\rho_1,\ldots,\rho_n)$, with $\rho_i=|\psi_i\rangle\langle\psi_i|$, $i=1,\cdots,n$, simultaneous realification is characterized by the Gram matrix $G_{ij}=\langle\psi_i|\psi_j\rangle$: the collection is set-imaginarity-free if and only if $DGD^\dagger$ is real for some diagonal unitary $D$. Writing $G_{ij}=|G_{ij}|e^{\rmi\alpha_{ij}}$ and $D=\operatorname{diag}(e^{\rmi\phi_1},\ldots,e^{\rmi\phi_n})$, this is equivalent to
\be
    \alpha_{ij}+\phi_i-\phi_j\equiv0\pmod{\pi}
    \label{eq:phase-compatibility}
\ee
for every nonzero entry $G_{ij}$. These phase constraints admit a graph-theoretic characterization. Let $\Gamma$ be the support graph of $G$, with an edge $\{i,j\}$ whenever $G_{ij}\neq0$ and $i\neq j$. For any cycle $C=(i_1,\ldots,i_k,i_1)$, its Bargmann invariant is $\Delta(C)=\prod_{r=1}^kG_{i_ri_{r+1}}$, where $i_{k+1}=i_1$. By fixing the phases along a spanning forest, simultaneous realification reduces to the reality of the invariants associated with its fundamental cycles. Thus, only $|E|-|V|+c$ cycle invariants need to be tested, where $c$ is the number of connected components. In particular, a forest imposes no constraints, while a complete support graph requires only third-order invariants. See  Lemma~\ref{lem:real-gram} and Proposition~\ref{pro:cycle-criterion} of the Supplemental Material~\cite{SM} for details.

For general mixed-state collections, the situation is fundamentally different. The reality of all trace words is equivalent to simultaneous unitary equivalence between $\vec{\rho}$ and $\overline{\vec{\rho}}$~, or, equivalently, to the existence of a common antiunitary symmetry $\Theta$ satisfying
\begin{equation}
    \Theta\rho_j\Theta^{-1}=\rho_j,\qquad \forall j.
    \label{eq:antiunitary-symmetry}
\end{equation}
Simultaneous realification, however, requires a common \emph{conjugation} $C$, namely, an antiunitary symmetry satisfying the additional condition
\begin{equation}
    C\rho_jC^{-1}=\rho_j,~ C^2=I,\quad \forall j.
    \label{eq:conjugation-symmetry}
\end{equation}
A common antiunitary symmetry need not imply the existence of such a conjugation. This distinction underlies the possible incompleteness of the trace-word reality criterion.

For a pair of Hermitian matrices $A,B$, introduce $T=A+\rmi B$. The matrix $T$ is \emph{unitarily equivalent to its transpose} (UET) if $UTU^\dagger=T^T$ for some unitary $U$, and \emph{unitarily equivalent to a complex symmetric matrix} (UECSM) if $(UTU^\dagger)^T=UTU^\dagger$ for some unitary $U$. By Specht's criterion~\cite{Specht1940}, all trace words in $A,B$ are real if and only if $T$ is UET, whereas simultaneous realification of $A,B$ is equivalent to $T$ being UECSM. Consequently, the two-state completeness problem reduces to determining when UET implies UECSM. These equivalences are established in Lemmas~\ref{lem:trace-reality-unitary-equivalence}-\ref{lem:UECSM} of the Supplemental Material~\cite{SM}.


 {\it Incompleteness of the trace-word reality criterion---}
The distinction between common antiunitary symmetries and common conjugations raises a fundamental question: can the trace-word reality criterion fail even when invariants of arbitrarily high order are considered? We answer this affirmatively by constructing explicit mixed-state counterexamples.

To demonstrate this incompleteness, consider four Hermitian matrices on $\mathbb C^2\otimes\mathbb C^2$,
\be
    \begin{aligned}
        \Gamma_1&=\sigma_x\otimes I_2,&
        \Gamma_2&=\sigma_z\otimes\sigma_x,\\
        \Gamma_3&=\sigma_z\otimes\sigma_z,&
        \Gamma_4&=\sigma_y\otimes I_2,
    \end{aligned}
    \label{eq:clifford-generators}
\ee
satisfying $\Gamma_i\Gamma_j+\Gamma_j\Gamma_i=2\delta_{ij}I_4$. Define four distinct full-rank density operators by
\be
    \rho_j=\frac{1}{4}(I_4+t\Gamma_j),
    \qquad j=1,\ldots,4,~ 0<t<1.
    \label{eq:clifford-states}
\ee
The antiunitary operator $\Theta=\Gamma_1\Gamma_2\Gamma_3\mathcal K$, where $\mathcal K$ denotes complex conjugation, satisfies $\Theta\Gamma_j\Theta^{-1}=\Gamma_j$ for all $j$ and $\Theta^2=-I_4$. Hence, all Bargmann invariants of the family are real. However, the $\Gamma_j$ generate the full matrix algebra $M_4(\mathbb C)$, so any common antiunitary symmetry must differ from $\Theta$ by a phase and therefore also square to $-I_4$. Thus, no common conjugation exists, and the family has set imaginarity despite the reality of all its Bargmann invariants.

We further construct three-state counterexamples in dimension six and two-state counterexamples in dimension eight (see Propositions~\ref{prop:three_state_highdim_incomplete} and~\ref{prop:high_dimensional_bargmann} of the Supplemental Material~\cite{SM}).  These counterexamples establish a fundamental limitation of detection based on the reality of Bargmann invariants, even when invariants of arbitrarily high order are available.


 {\it Complete dimension--cardinality classification and detection bounds---}
These results motivate a complete classification of the dimension--cardinality regimes in which the criterion is sufficient. The following theorem settles this question.

\begin{theorem}
    Let $d\geq2$ and $n\geq2$. Then
    \be
        L_{d,n}<\infty
        \iff
        \begin{cases}
            d\leq7, & n=2,\\
            d\leq5, & n=3,\\
            d\leq3, & n\geq4.
        \end{cases}
    \ee
\end{theorem}

For two-state families, the classification follows from the UET--UECSM correspondence and the result of Garcia and Tener~\cite{GarciaTener2012} that every UET matrix of size at most seven is UECSM, whereas counterexamples exist in dimension eight. For three-state families, completeness for $d\leq5$ follows from the structure of common antiunitary symmetries, while explicit counterexamples establish incompleteness for $d\geq6$. For $n\geq4$, the Clifford construction and its extensions establish incompleteness for $d\geq4$. Detailed proofs are given in the Supplemental Material~\cite{SM}.

In contrast, the trace-word reality criterion is complete for pure-state families in arbitrary finite dimensions. The Gram-matrix cycle criterion yields an optimal uniform detection bound depending only on the Hilbert-space dimension.

\begin{theorem}\label{thm:pure-state-detection}
    Let $\vec{\rho}=(\rho_1,\ldots,\rho_n)$ be a finite family of pure states on $\mathbb C^d$, where $d\geq2$. Then $\vec{\rho}$ is set-imaginarity-free if and only if $\rIm\Delta_w(\vec{\rho})=0$ for every word $w$ with $3\leq |w|\leq d+1$. Moreover, the bound $d+1$ is optimal uniformly over all finite pure-state families on $\mathbb C^d$.
\end{theorem}

The proof exploits the rank constraint $r(G)\leq d$, which excludes chordless cycles longer than $d+2$ and forces those of length $d+2$ to have real Bargmann invariants. The resulting bound $d+1$ is shown to be optimal by an explicit Gram-matrix construction (see Theorem~\ref{thm:pure_state_optimal_detection} of the Supplemental Material~\cite{SM}). We next establish a universal lower bound on the detection order for general state families.

\begin{proposition}\label{lowerbound}
    For every $d\geq3$ and $n\geq2$, the optimal uniform detection length satisfies $L_{d,n}\geq2d$.
\end{proposition}

To establish this bound, let $H_d=\operatorname{diag}(h_0,\ldots,h_{d-1})$, where $h_j=\cos(\pi/(2d)+2\pi j/d)$, and let $K_d$ be the Hermitian adjacency matrix of a $d$-cycle with unit edge weights except for $(K_d)_{d-1,0}=\rmi$ and $(K_d)_{0,d-1}=-\rmi$. Define the full-rank density operators
\bex
\rho_d=\frac{1}{d}\left(I_d+\frac{H_d}{4}\right),
\quad
\sigma_d=\frac{1}{d}\left(I_d+\frac{K_d}{4}\right).
\eex
The key observation is that a nonreal trace word in $H_d$ and $K_d$ requires at least $d$ occurrences of each matrix. Indeed, a closed walk with nonzero winding number requires at least $d$ occurrences of $K_d$, while cyclic averaging and reflection symmetry force the trace to be real whenever fewer than $d$ occurrences of $H_d$ are present. Consequently, all trace words in $\rho_d$ and $\sigma_d$ of length less than $2d$ are real, whereas
\bex
\rIm\tr(\rho_d^{d-1}\sigma_d\rho_d\sigma_d^{d-1})
=-\frac{d\sin(2\pi/d)}{2^{d-2}(4d)^{2d}}\neq0.
\label{eq:nonreal-word-2d}
\eex
Since $\rho_d$ has a nondegenerate spectrum, the same construction also establishes $L_{d,2}^{\mathrm{nd}}\geq2d$. The extension to $n>2$ follows by adjoining distinct convex combinations of $\rho_d$ and $\sigma_d$ (see Proposition~\ref{prop:cycle_twostate_all_d} of the Supplemental Material~\cite{SM}).

The exact detection lengths and rigorous bounds are summarized in Table~\ref{tab:detection-lengths}. In particular, $L_{3,n}=6$ for all $n\geq2$ and $L_{4,2}=9$. Remarkably, for a pair of qutrit states $\rho$ and $\sigma$, a single sixth-order Bargmann invariant suffices: the pair is set-imaginarity-free if and only if
\bex
\rIm\tr(\rho\sigma\rho^2\sigma^2)=0.
\eex
The proof is given in Corollary~\ref{cor:qutrit_single} of the Supplemental Material~\cite{SM}. The exact detection lengths in the remaining finite intervals are still unknown.

\begin{table*}[t]
    \centering
\caption{Optimal trace-word detection lengths for mixed-state
    and pure-state families on $\mathbb C^d$.
    Equalities denote exact values, inequalities denote rigorous
    bounds, and $\infty$ indicates incompleteness at all orders.
    The unrestricted detection lengths $L_{d,n}$ coincide with
    those for full-rank mixed-state families, while
    $L_d^{\mathrm{pure}}$ denotes the optimal uniform detection
    length for pure-state families.
    All propositions and theorems cited in parentheses refer
    to the Supplemental Material~\cite{SM}.}
    \label{tab:detection-lengths}
    \footnotesize
    \setlength{\tabcolsep}{4pt}
    \renewcommand{\arraystretch}{1.18}
    \begin{ruledtabular}
        \begin{tabular}{ccccc}
            & \multicolumn{3}{c}{Mixed-state families}
            & Pure-state families\\
            \cline{2-4}
            $d$ & $n=2$ & $n=3$ & $n\geq4$
            & Uniform (Thm.~\ref{thm:pure_state_optimal_detection})\\
            \hline
            $2$
            & $L_{2,2}=0$~\cite{LiWagnerZhang2026}
            & $L_{2,3}=3$~\cite{LiWagnerZhang2026}
            & $L_{2,n}=3$~\cite{LiWagnerZhang2026}
            & $L_2^{\mathrm{pure}}=3$ \\
            $3$
            & $L_{3,2}=6$ (Prop.~\ref{prop:qutrit_optimal_length})
            & $L_{3,3}=6$ (Prop.~\ref{prop:qutrit_optimal_length})
            & $L_{3,n}=6$ (Prop.~\ref{prop:qutrit_optimal_length})
            & $L_3^{\mathrm{pure}}=4$ \\
            $4$
            & $L_{4,2}=9$ (Prop.~\ref{prop:ququart_nine})
            & $9\leq L_{4,3}\leq10$ (Prop.~\ref{prop:ququart_three_all})
            & $L_{4,n}=\infty$ (Prop.~\ref{prop:multistate_highdim_incomplete})
            & $L_4^{\mathrm{pure}}=5$ \\
            $5$
            & $10\leq L_{5,2}\leq15$ (Prop.~\ref{prop:five_seven_dim})
            & $10\leq L_{5,3}\leq18$ (Prop.~\ref{prop:ququint_three_eighteen})
            & $L_{5,n}=\infty$ (Prop.~\ref{prop:multistate_highdim_incomplete})
            & $L_5^{\mathrm{pure}}=6$ \\
            $6$
            & $12\leq L_{6,2}\leq22$ (Prop.~\ref{prop:five_seven_dim})
            & $L_{6,3}=\infty$ (Prop.~\ref{prop:three_state_highdim_incomplete})
            & $L_{6,n}=\infty$ (Prop.~\ref{prop:three_state_highdim_incomplete})
            & $L_6^{\mathrm{pure}}=7$ \\
            $7$
            & $14\leq L_{7,2}\leq26$ (Prop.~\ref{prop:five_seven_dim})
            & $L_{7,3}=\infty$ (Prop.~\ref{prop:three_state_highdim_incomplete})
            & $L_{7,n}=\infty$ (Prop.~\ref{prop:three_state_highdim_incomplete})
            & $L_7^{\mathrm{pure}}=8$ \\
            $\geq8$
            & $L_{d,2}=\infty$ (Prop.~\ref{prop:high_dimensional_bargmann})
            & $L_{d,3}=\infty$ (Prop.~\ref{prop:high_dimensional_bargmann})
            & $L_{d,n}=\infty$ (Prop.~\ref{prop:high_dimensional_bargmann})
            & $L_d^{\mathrm{pure}}=d+1$ \\
        \end{tabular}
    \end{ruledtabular}
\end{table*}

From an operational perspective, these bounds quantify the order of cyclic interference tests needed for uniform detection: at most $d+1$ for pure-state families, but at least $2d$ in the worst case for general state families when $d\geq3$. More fundamentally, in the incomplete regimes, even trace words of arbitrarily high order cannot provide complete detection through their reality alone. This raises another question: can additional spectral structure restore completeness?


{\it Spectral nondegeneracy restores completeness---}
We show that completeness can be restored by imposing a spectral condition on the state family. Specifically, let $\vec{\rho}=(\rho_1,\ldots,\rho_n)$ and suppose that some real linear combination
\bex
    H=\sum_{r=1}^{n}t_r\rho_r,\quad t_r\in\mathbb R,
    \label{eq:nondegenerate-assumption}
\eex
has a nondegenerate spectrum. For $d\geq3$, this condition can be satisfied even when every individual density operator has a degenerate spectrum.

The role of spectral nondegeneracy follows from the antiunitary characterization. If all trace words are real, the family admits a common antiunitary symmetry $\Theta$, which also preserves $H$. Since $H$ has a nondegenerate spectrum, its eigenvectors satisfy $\Theta|j\rangle=e^{\rmi\phi_j}|j\rangle$. By antiunitarity, $\Theta^2|j\rangle=|j\rangle$ for every $j$, and hence $\Theta^2=I_d$. Thus, $\Theta$ is a common conjugation, and the family is simultaneously realifiable. Furthermore, finite-order completeness is guaranteed by the following theorem.

\begin{theorem}\label{thm:nd-finite-criterion}
    Let $\vec{\rho}=(\rho_1,\ldots,\rho_n)$ be a family of density operators on $\mathbb C^d$ whose real linear span contains a matrix with a nondegenerate spectrum. Then $\vec{\rho}$ is set-imaginarity-free if and only if $\rIm\Delta_w(\vec{\rho})=0$ for every word $w$ with $|w|\leq d^2$. Moreover, for $d\geq3$ and $n\geq2$,
    \be
        2d\leq L_{d,n}^{\mathrm{nd}}\leq d^2.
    \ee
\end{theorem}

Let $h_1,\ldots,h_d$ be the distinct eigenvalues of $H$, with spectral projectors $P_i=\prod_{j\neq i}(H-h_jI_d)/(h_i-h_j)$. In the eigenbasis of $H$,
\bex
    \tr(P_{i_1}\rho_{r_1}\cdots P_{i_k}\rho_{r_k})
    =\prod_{a=1}^{k}(\rho_{r_a})_{i_ai_{a+1}},
    \quad i_{k+1}=i_1.
    \label{eq:spectral-cycle-products}
\eex
Since each $P_i$ is a real polynomial in $H$ of degree at most $d-1$, every such cycle product is a real linear combination of trace words of length at most $kd$. The fundamental cycles of the associated support multigraph have length at most $d$, including two-edge cycles formed by parallel edges. Hence, the reality of trace words up to order $d^2$ ensures the phase compatibility required to simultaneously realify the family by a common diagonal unitary. This phase-consistency argument parallels the pure-state Gram-graph criterion, with the matrix-element support multigraph in a nondegenerate eigenbasis replacing the Gram graph. The proof is given in the Supplemental Material~\cite{SM}.

Interestingly, spectral nondegeneracy yields a further simplification: the multistate detection problem reduces to the two-state case.

\begin{proposition}\label{thm:nd-two-state-reduction}
    For every $d\geq3$ and $n\geq2$, under the spectral nondegeneracy assumption,
    \be
        L_{d,n}^{\mathrm{nd}}=L_{d,2}^{\mathrm{nd}}.
        \label{eq:nd-two-state-reduction}
    \ee
\end{proposition}

The proof selects two real linear combinations $H$ and $K$ of the states, where $H$ has a nondegenerate spectrum and the off-diagonal support of $K$ contains that of every state in the eigenbasis of $H$. After affine normalization, the two-state criterion ensures that $H$ and $K$ are simultaneously realifiable. The remaining phase constraints $\rIm[(\rho_r)_{ij}\overline{K_{ij}}]=0$ are then obtained from trace words of length at most $2d-1$ by the invertibility of the second compound matrix of the associated Vandermonde matrix. Since $K$ contains the off-diagonal support of every state, the same diagonal unitary simultaneously realifies the entire family. Since $L_{d,2}^{\mathrm{nd}}\geq2d$, these constraints do not increase the detection order. The reverse inequality follows by adjoining convex combinations to a two-state family (see Theorem~\ref{thm:nondegenerate_reduction} of the Supplemental Material~\cite{SM}).

Combining the two theorems with the universal lower bound gives
\be
    2d\leq L_{d,n}^{\mathrm{nd}}
    =L_{d,2}^{\mathrm{nd}}\leq d^2,
    \quad d\geq3,\quad n\geq2.
    \label{eq:nd-general-bounds}
\ee
The corresponding detection bounds are summarized in Table~\ref{tab:nondegenerate_detection}.
\begin{table}[t]
    \centering
    \caption{Optimal uniform detection lengths
        $L_{d,n}^{\mathrm{nd}}$ under spectral nondegeneracy.
        Equalities denote exact values, and inequalities denote
        rigorous bounds. For $d\geq3$, the detection length is
        independent of the number of states $n\geq2$. The propositions cited in parentheses refer
        to the Supplemental Material~\cite{SM}.}
    \label{tab:nondegenerate_detection}
    \footnotesize
    \setlength{\tabcolsep}{4pt}
    \renewcommand{\arraystretch}{1.18}
    \begin{ruledtabular}
        \begin{tabular}{ccc}
            $d$ & $n$ & Optimal detection length\\
            \hline
            $2$ & $2$
            & $L_{2,2}^{\mathrm{nd}}=0$~\cite{LiWagnerZhang2026}\\
            & $n\geq3$
            & $L_{2,n}^{\mathrm{nd}}=3$~\cite{LiWagnerZhang2026}\\
            $3$ & $n\geq2$
            & $L_{3,n}^{\mathrm{nd}}=6$
            (Prop.~\ref{prop:qutrit_optimal_length})\\
            $4$ & $n\geq2$
            & $L_{4,n}^{\mathrm{nd}}=9$
            (Prop.~\ref{prop:ququart_nine})\\
            $5$ & $n\geq2$
            & $10\leq L_{5,n}^{\mathrm{nd}}\leq15$
            (Prop.~\ref{prop:five_seven_dim})\\
            $6$ & $n\geq2$
            & $12\leq L_{6,n}^{\mathrm{nd}}\leq22$
            (Prop.~\ref{prop:five_seven_dim})\\
            $7$ & $n\geq2$
            & $14\leq L_{7,n}^{\mathrm{nd}}\leq26$
            (Prop.~\ref{prop:five_seven_dim})\\
            $\geq8$ & $n\geq2$
            & $2d\leq L_{d,n}^{\mathrm{nd}}\leq d^2$\\
        \end{tabular}
    \end{ruledtabular}
\end{table}

These results show that a family with real trace words but no common real representation must have a degenerate spectrum for every matrix in the real linear span of its states. Since the spectral nondegeneracy condition holds on an open, dense, and full-measure subset of $\mathcal S(d)^n$ (see Section~VI of the Supplemental Material~\cite{SM}), finite-order completeness holds for generic families in arbitrary dimensions. Moreover, for $d\geq3$, the optimal detection length under this spectral condition is independent of the number of states.


{\it Conclusion and discussion---}
We have established a systematic characterization of the completeness and detection limits of Bargmann-invariant reality tests for set imaginarity. For pure-state families, we obtained the optimal uniform detection order $d+1$. For general mixed-state families, we showed that the reality of all Bargmann invariants does not necessarily imply simultaneous realification, and completely classified the dimension--cardinality regimes in which the criterion is complete. We further established a universal lower bound of $2d$ for $d\geq3$ and $n\geq2$. Remarkably, spectral nondegeneracy restores completeness in arbitrary dimensions and reduces the optimal detection-order problem for multistate families to the two-state case. The spectral nondegeneracy condition holds on an open, dense, and full-measure subset of $\mS(d)^n$ (see Supplemental Material~\cite{SM}). Thus, finite-order detection is sufficient for almost all finite families of states in arbitrary dimensions.

Several questions remain open. Determining the remaining optimal detection lengths in the remaining complete regimes, particularly for mixed-state pairs in dimensions five, six, and seven, may require exploiting cycle-phase constraints beyond general matrix-algebra bounds. Another direction is to establish quantitative relations between finite-order Bargmann invariants and set-imaginarity measures~\cite{Guo2026pra}, including their implications for detection under finite measurement precision. More broadly, our incompleteness results motivate the development of relational criteria beyond the reality of individual Bargmann invariants.


\begin{acknowledgements}
This work is supported by the National Natural Science Foundation of China under Grant No.~12471434, the Program for Young Talents of Science and Technology in Universities of Inner Mongolia Autonomous Region under Grant No. NJYT25010, the High-Level Talent Research Start-up Fund of Inner Mongolia University under Grant No. 10000-A260015/501, and the Inner Mongolia Autonomous Region Science and Technology Plan Projects under Grant Nos. 2025KYPT0098 and 2026KYPT0006.
\end{acknowledgements}


\onecolumngrid
\clearpage
\newpage

\setcounter{secnumdepth}{2}
\setcounter{section}{0}
\setcounter{subsection}{0}
\setcounter{equation}{0}
\setcounter{theorem}{0}
\setcounter{conjecture}{0}
\setcounter{lemma}{0}
\setcounter{pro}{0}
\setcounter{proposition}{0}
\setcounter{definition}{0}
\setcounter{remark}{0}
\setcounter{example}{0}

%
%
%

\begin{center}
    {\large\bfseries
        Supplemental Material on ``Sufficiency and Limits of
        Bargmann-Invariant Tests for Set Imaginarity''\par}
\end{center}

\vspace{0.8em}

\section{Preliminary Results}\label{sm:sec:pr}

In this section, we provide the mathematical preliminaries underlying the characterization and detection of set imaginarity in the main text. We first recall the basic properties of trace-word invariants, then establish the graph-theoretic characterization of simultaneous realification for pure-state families, and finally investigate the connections between trace-word invariants, simultaneous unitary equivalence, and antiunitary symmetries.

\subsection{Trace-Word Invariants and Set Imaginarity}\label{sm:subsec:twsi}

Let $\vec{\rho}=(\rho_1,\ldots,\rho_n)$ be a finite family of density operators on $\mathbb C^d$. For any index sequence $w=(i_1,\ldots,i_m)$, where repetitions are allowed, the associated generalized Bargmann invariant is given by
\begin{equation}
	\Delta_w(\vec{\rho})=\tr(\rho_{i_1}\cdots\rho_{i_m}).
	\label{eq:bargmann-invariant}
\end{equation}
We refer to $\Delta_w(\vec{\rho})$ as a trace-word invariant of length $m$, and denote the length of $w$ by $|w|=m$.

Although set imaginarity is invariant under relabeling of the states, an individual trace-word invariant generally depends on the order of its factors. By the cyclicity of the trace and the Hermiticity of density operators, we have
\begin{align}
	\Delta_{i_1i_2\cdots i_m}
	=\Delta_{i_2\cdots i_mi_1},~ \Delta_{i_mi_{m-1}\cdots i_1}=\overline{\Delta_{i_1i_2\cdots i_m}}.
	\label{eq:trace-word-symmetry}
\end{align}
Consequently, when testing the reality of trace-word invariants, it suffices to consider one representative from each equivalence class under cyclic permutations and reversal. For instance, for six distinct states, the $6!=720$ possible orderings reduce to $6!/(2\times6)=60$ equivalence classes. More generally, for $m\geq3$ distinct indices, the number of such equivalence classes is $(m-1)!/2$. When repeated indices are allowed, the sizes of the equivalence classes may vary.

The reality of all trace-word invariants is necessary for simultaneous realification of a family of quantum states by a single unitary transformation. The trace-word criterion is said to be complete for a given class of state families if this condition is also sufficient. When completeness holds, the next question is to determine the minimal trace-word length required for detection.

As defined in the main text, the optimal detection length is given by
\begin{equation}
	L_{d,n}:=\inf\left\{L\in\mathbb Z_{\geq0}:
	\begin{array}{l}
		\forall\,\vec\rho\in\mathcal D(\mathbb C^d)^n,        \operatorname{Im}\Delta_w(\vec\rho)=0\ \forall\,|w|\leq L
		\Longrightarrow \vec\rho\text{ is set-imaginarity-free}
	\end{array}
	\right\},
	\label{eq:optimal_detection_length}
\end{equation}
with the convention $\inf\varnothing=\infty$. The corresponding quantity $L_{d,n}^{\mathrm{nd}}$ is defined by restricting the above condition to families whose real linear span contains a matrix with a nondegenerate spectrum.

\subsection{Gram Matrices and Support Graphs}\label{sm:subsec:gmsg}

For pure-state families, simultaneous realification can be formulated in terms of Gram matrices and the phases of their nonzero entries. Let $\vec{\rho}=(\rho_1,\ldots,\rho_n)$ be a finite family of pure states on $\mathbb C^d$, where $\rho_i=|\psi_i\rangle\langle\psi_i|$. The associated Gram matrix $G=(G_{ij})$ is defined by $G_{ij}=\langle\psi_i|\psi_j\rangle$. Two ordered tuples of vectors in the same Hilbert space are unitarily equivalent if and only if their Gram matrices coincide~\cite{suppl-LiTan2025}.

Since each pure-state vector can be independently rephased without changing its density operator, we consider the phase transformations $|\psi_i\rangle\mapsto e^{-\rmi\phi_i}|\psi_i\rangle$. These induce the transformation $G\mapsto DGD^\dagger$, where $D=\operatorname{diag}(e^{\rmi\phi_1},\ldots,e^{\rmi\phi_n})$. This observation leads to the following criterion.

\begin{lemma}\label{lem:real-gram}
	A finite family of pure states $\vec{\rho}$ on $\mathbb C^d$ is set-imaginarity-free if and only if there exists a diagonal unitary matrix $D$ such that $DGD^\dagger$ is real.
\end{lemma}

\begin{proof}
	Suppose first that $\vec{\rho}$ is set-imaginarity-free. Then there exists a unitary operator $U$ such that $U\rho_iU^\dagger$ is real for every $i$. Since each $\rho_i=|\psi_i\rangle\langle\psi_i|$ is pure, the real rank-one projection $U\rho_iU^\dagger$ admits a normalized real eigenvector $|u_i\rangle$ corresponding to its nonzero eigenvalue. Hence, we may write $U|\psi_i\rangle=e^{\rmi\theta_i}|u_i\rangle$, where $|u_i\rangle\in\mathbb R^d$. Let $D=\operatorname{diag}(e^{\rmi\theta_1},\ldots,e^{\rmi\theta_n})$. Then
	\[
	(DGD^\dagger)_{ij}
	=e^{\rmi(\theta_i-\theta_j)}
	\langle\psi_i|\psi_j\rangle
	=\langle u_i|u_j\rangle\in\mathbb R.
	\]
	Hence, $DGD^\dagger$ is real.
	
	Conversely, suppose that $G'=DGD^\dagger$ is real for some diagonal unitary matrix $D=\operatorname{diag}(e^{\rmi\theta_1},\ldots,e^{\rmi\theta_n})$. Since $G'$ is real symmetric and positive semidefinite, with $r(G')\leq d$, there exists $V\in\mathbb R^{d\times n}$ such that $G'=V^TV$. Denote the columns of $V$ by $|u_i\rangle$ and define $|\phi_i\rangle=e^{-\rmi\theta_i}|\psi_i\rangle$. Then
	\[
	\langle\phi_i|\phi_j\rangle
	=(G')_{ij}
	=\langle u_i|u_j\rangle.
	\]
	Thus, the two vector families have identical Gram matrices. Define a linear map $T$ between their spans by $T(\sum_i a_i|\phi_i\rangle)=\sum_i a_i|u_i\rangle$. The equality of their Gram matrices implies that $\left\|\sum_i a_i|\phi_i\rangle\right\|^2=\left\|\sum_i a_i|u_i\rangle\right\|^2$ for arbitrary complex coefficients $a_i$. Hence, $T$ is well defined and is a linear isometry. Since the two spans have the same dimension, their orthogonal complements also have the same dimension. Therefore, $T$ extends to a unitary operator $U$ on $\mathbb C^d$ satisfying $U|\phi_i\rangle=|u_i\rangle$ for all $i$. Consequently, $U\rho_iU^\dagger
	=|u_i\rangle\langle u_i|\in M_d(\mathbb R)$ for every $i$, proving that $\vec{\rho}$ is set-imaginarity-free.
\end{proof}

\begin{figure*}[ht]
	\centering
	\includegraphics[width=0.8\linewidth]{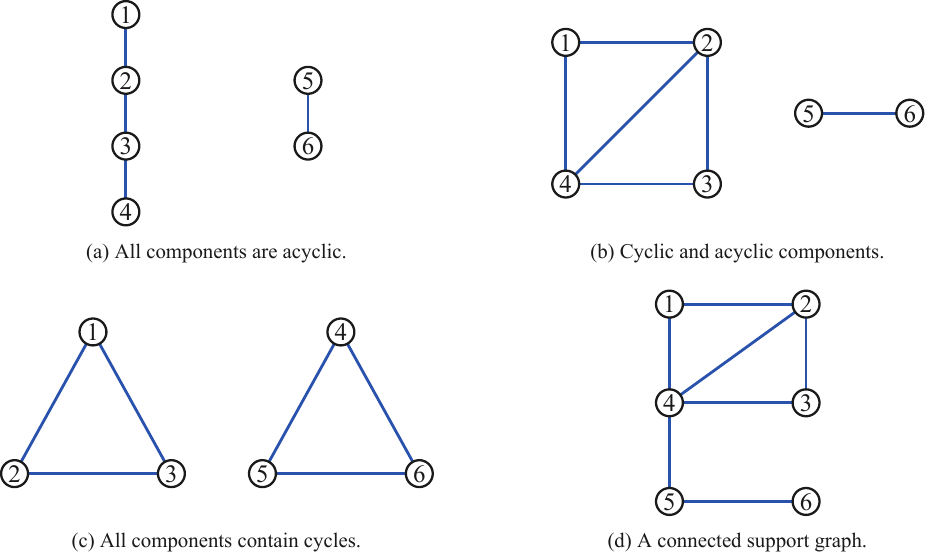}
	\caption{Four representative support-graph configurations relevant to simultaneous realification. Acyclic components are always realifiable, whereas components containing cycles require additional phase-compatibility conditions determined by their cycle products.}
	\label{fig:four_support_graphs}
\end{figure*}

To understand the conditions under which such a diagonal unitary matrix exists, we introduce the undirected support graph $\Gamma=(V,E)$ associated with the Gram matrix $G$, where $V=\{1,\ldots,n\}$ and
\[
E=\{\{i,j\}:1\leq i<j\leq n,\ G_{ij}\neq0\}.
\]
Thus, two vertices are connected by an edge if and only if the corresponding pure states are nonorthogonal. For each nonzero off-diagonal Gram-matrix entry, write $G_{ij}=|G_{ij}|e^{\rmi\alpha_{ij}}$, where $\alpha_{ji}\equiv-\alpha_{ij}\pmod{2\pi}$. Under the diagonal unitary transformation $D=\operatorname{diag}(e^{\rmi\phi_1},\ldots,e^{\rmi\phi_n})$, we have
\[
(DGD^\dagger)_{ij}
=|G_{ij}|e^{\rmi(\alpha_{ij}+\phi_i-\phi_j)}.
\]
By Lemma~\ref{lem:real-gram}, the family $\vec{\rho}$ is set-imaginarity-free if and only if there exist phases $\phi_1,\ldots,\phi_n$ satisfying
\begin{equation}
	\alpha_{ij}+\phi_i-\phi_j\equiv0\pmod{\pi}
	\label{eq:phase-compatibility}
\end{equation}
for every edge $\{i,j\}\in E$. We first illustrate this phase-compatibility condition through the four representative support-graph configurations shown in Fig.~\ref{fig:four_support_graphs}.

In Fig.~\ref{fig:four_support_graphs}(a), both connected components are acyclic. For the first component, we may choose $\phi_1=0$ and successively set $\phi_2=\alpha_{12}$, $\phi_3=\alpha_{12}+\alpha_{23}$, and $\phi_4=\alpha_{12}+\alpha_{23}+\alpha_{34}$. Similarly, for the second component, we may take $\phi_5=0$ and $\phi_6=\alpha_{56}$. These phase choices satisfy Eq.~\eqref{eq:phase-compatibility} for every edge of the support graph. Therefore, the corresponding pure-state family is always set-imaginarity-free, regardless of the initial phases of its nonzero Gram-matrix entries.

In Fig.~\ref{fig:four_support_graphs}(b), the support graph consists of a cyclic component on vertices $1,2,3,4$ and an acyclic component on vertices $5,6$. For the first component, consider the edges $\{1,2\}$, $\{2,4\}$, and $\{4,3\}$. We may choose $\phi_1=0$, $\phi_2=\alpha_{12}$, $\phi_4=\alpha_{12}+\alpha_{24}$, and $\phi_3=\alpha_{12}+\alpha_{24}+\alpha_{43}$. These choices make the entries corresponding to the three selected edges positive real. However, the remaining edges $\{1,4\}$ and $\{2,3\}$ impose two additional phase-compatibility conditions:
\bea
\alpha_{12}+\alpha_{24}+\alpha_{41}
\equiv0\pmod{\pi},\quad
\alpha_{23}+\alpha_{34}+\alpha_{42}
\equiv0\pmod{\pi}.
\eea
Equivalently, these conditions can be expressed as
\bea
\rIm(G_{12}G_{24}G_{41})=0,\quad
\rIm(G_{23}G_{34}G_{42})=0.
\eea
The second component can always be made real independently by choosing $\phi_5=0$ and $\phi_6=\alpha_{56}$. Consequently, a diagonal unitary matrix $D$ making the entire Gram matrix real exists if and only if the two triangular cycle products above are real.

In Fig.~\ref{fig:four_support_graphs}(c), both connected components contain a triangular cycle. For the first component, choosing $\phi_1=0$, $\phi_2=\alpha_{12}$, and $\phi_3=\alpha_{12}+\alpha_{23}$ makes the entries corresponding to edges $\{1,2\}$ and $\{2,3\}$ positive real. The remaining edge $\{3,1\}$ can also be made real if and only if $\alpha_{12}+\alpha_{23}+\alpha_{31}\equiv0\pmod{\pi}$. The same argument applies independently to the second component. Hence, the entire Gram matrix can be made real if and only if
\bea
\rIm(G_{12}G_{23}G_{31})=0,\quad
\rIm(G_{45}G_{56}G_{64})=0.
\eea

Finally, Fig.~\ref{fig:four_support_graphs}(d) illustrates a connected support graph. Compared with Fig.~\ref{fig:four_support_graphs}(b), the vertices $5,6$ are now connected to the first four vertices through the additional edge $\{4,5\}$. Once the phases of vertices $1,2,3,4$ have been chosen, we may further set $\phi_5=\phi_4+\alpha_{45}$ and $\phi_6=\phi_5+\alpha_{56}$. These additional phase choices introduce no new compatibility conditions, since the edges $\{4,5\}$ and $\{5,6\}$ do not belong to any cycle. Therefore, the existence of a diagonal unitary matrix $D$ making the Gram matrix real is determined by exactly the same two triangular cycle conditions as in Fig.~\ref{fig:four_support_graphs}(b).

These examples illustrate that edge phases along a spanning forest can always be removed by rephasing, leaving only compatibility conditions associated with fundamental cycles. To formalize this observation, we first relate Bargmann invariants to closed walks in the support graph.

For a pure-state family, the Bargmann invariant associated with an index sequence $(i_1,\ldots,i_k)$ can be expressed in terms of Gram-matrix entries as
\begin{equation}
	\Delta_{i_1\cdots i_k}
	=\prod_{r=1}^{k}G_{i_ri_{r+1}},
	\quad i_{k+1}=i_1.
	\label{eq:gram-bargmann}
\end{equation}
Each nonzero Bargmann invariant corresponds to a closed walk in the support graph $\Gamma$ after omitting consecutive repeated indices, including cyclically consecutive ones, with the trivial case corresponding to a walk of length zero. Cyclic permutations preserve its value, whereas reversing the walk yields its complex conjugate.

Of particular interest are the invariants associated with simple cycles. A simple cycle in $\Gamma$ is a closed path $C=(i_1,\ldots,i_m,i_1)$, where $m\geq3$ and $i_1,\ldots,i_m$ are pairwise distinct. Its associated Bargmann invariant is
\begin{equation}
	\Delta(C)=\Delta_{i_1\cdots i_m}
	=\prod_{r=1}^{m}G_{i_ri_{r+1}},
	\quad i_{m+1}=i_1.
\end{equation}
The reality of $\Delta(C)$ is independent of the starting vertex and orientation of the cycle.

To identify a sufficient collection of cycle invariants for simultaneous realification, we introduce spanning forests and their fundamental cycles. A spanning tree of a connected graph is a connected acyclic subgraph containing all its vertices. A spanning forest $T=(V,E_T)$ of $\Gamma$ consists of a spanning tree for each connected component. For every non-tree edge $e=\{i,j\}\in E\setminus E_T$, let $P_T(i,j)$ denote the unique path in $T$ connecting $i$ and $j$. Adding $e$ to this path produces the fundamental cycle
\begin{equation}
	C_e=P_T(i,j)\cup\{e\}.
\end{equation}
The following result shows that the reality of the Bargmann invariants associated with these fundamental cycles is sufficient for simultaneous realification.

The Gram-matrix reconstruction methods of Chien and Waldron~\cite{suppl-ChienWaldron2016} and Oszmaniec \emph{et al.}~\cite{suppl-Oszmaniec2024} show that the phases of nonzero Gram-matrix entries are determined, up to individual rephasing of the state vectors, by the Bargmann invariants associated with fundamental cycles. If the support graph $\Gamma$ has $c$ connected components, the number of fundamental cycles associated with any spanning forest is
\begin{equation}
	\beta_1(\Gamma)=|E|-|V|+c,
	\label{eq:cycle-rank}
\end{equation}
which is the cycle rank of the graph. In particular, a forest has no cycle constraints, while each unicyclic component contributes exactly one fundamental-cycle condition. We now formulate the general criterion suggested by the preceding examples.

\begin{pro}\label{pro:cycle-criterion}
	Let $\vec{\rho}=(\rho_1,\ldots,\rho_n)$ be a finite family of pure states on $\mathbb C^d$, and let $\Gamma=(V,E)$ be its support graph. Then the following statements are equivalent:
	\begin{enumerate}[label=\upshape(\roman*)]
		\item $\vec{\rho}$ is set-imaginarity-free.
		\item For every simple cycle $C$ in $\Gamma$, $\rIm\Delta(C)=0$.
		\item For some spanning forest $T=(V,E_T)$ of $\Gamma$, $\rIm\Delta(C_e)=0$ for every $e\in E\setminus E_T$, where $C_e$ denotes the fundamental cycle associated with $e$.
	\end{enumerate}
	Moreover, condition $\mathrm{(iii)}$ holds for some spanning forest if and only if it holds for every spanning forest.
\end{pro}

\begin{proof}
	(i)$\Rightarrow$(ii). If $\vec{\rho}$ is set-imaginarity-free, there exists a common unitary operator $U$ such that $U\rho_iU^\dagger$ is real for every $i$. By unitary invariance, all Bargmann invariants are real, including those associated with simple cycles.
	
	(ii)$\Rightarrow$(iii). Every fundamental cycle is a simple cycle, so this implication is immediate.
	
	(iii)$\Rightarrow$(i). Suppose that the Bargmann invariants associated with all fundamental cycles of a spanning forest $T=(V,E_T)$ are real. We construct a diagonal unitary matrix $D=\operatorname{diag}(e^{\rmi\phi_1},\ldots,e^{\rmi\phi_n})$ such that $DGD^\dagger$ is real.
	
	Consider each connected component separately and choose a root vertex $r$ with phase $\phi_r=0$. For each oriented tree edge $(a,b)$, write $G_{ab}=|G_{ab}|e^{\rmi\alpha_{ab}}$. For any vertex $v$ in the component, let $P_T(r,v)=(v_0=r,\ldots,v_\ell=v)$ be the unique tree path from the root to $v$, and define
	\[
	\phi_v=\sum_{k=0}^{\ell-1}\alpha_{v_kv_{k+1}}.
	\]
	The uniqueness of the tree path ensures that the phase assignment is well defined. For any tree edge $\{a,b\}\in E_T$ oriented away from the root, the unique path from $r$ to $b$ is obtained by extending $P_T(r,a)$ by the edge $(a,b)$, i.e., $P_T(r,b)=P_T(r,a)\cup\{(a,b)\}$. Hence, $\phi_b=\phi_a+\alpha_{ab}$, which gives
	\[
	\widetilde G_{ab}:=(DGD^\dagger)_{ab}
	=|G_{ab}|e^{\rmi(\alpha_{ab}+\phi_a-\phi_b)}
	=|G_{ab}|>0.
	\]
	Thus, all Gram-matrix entries corresponding to tree edges become positive real. In particular, a connected component that is itself a tree requires no further compatibility conditions.
	
	It remains to examine the non-tree edges. Recall that cycle products are invariant under diagonal unitary transformations of $G$. Now consider any non-tree edge $e=\{i,j\}\in E\setminus E_T$. Let $P_T(i,j)=(v_0=i,\ldots,v_m=j)$ be the unique tree path connecting its endpoints. Together with the directed edge $j\to i$, it forms the fundamental cycle $C_e$. By the invariance of the cycle product and the positivity of all transformed tree-edge entries, we obtain
	\[
	\Delta(C_e)
	=\left(\prod_{k=0}^{m-1}|G_{v_kv_{k+1}}|\right)
	\widetilde G_{ji}.
	\]
	Since $\Delta(C_e)$ is real and the product in parentheses is strictly positive, we have
	\[
	\widetilde G_{ji}
	=\frac{\Delta(C_e)}
	{\prod_{k=0}^{m-1}|G_{v_kv_{k+1}}|}
	\in\mathbb R.
	\]
	By Hermiticity, $\widetilde G_{ij}$ is also real.
	
	Applying this argument to every non-tree edge shows that all entries corresponding to edges of $\Gamma$ are real. Moreover, the diagonal entries remain unchanged, and all zero entries are preserved under diagonal unitary transformations. Consequently, $\widetilde G=DGD^\dagger$ is a real matrix. By Lemma~\ref{lem:real-gram}, $\vec{\rho}$ is set-imaginarity-free.
	
	Finally, since (i) implies (ii), and (ii) implies (iii) for every spanning forest, condition (iii) holds for some spanning forest if and only if it holds for every spanning forest.
\end{proof}

Proposition~\ref{pro:cycle-criterion} establishes the completeness of the trace-word criterion for arbitrary finite pure-state families, since the reality of all trace-word invariants implies that of all fundamental-cycle invariants. For a support graph $\Gamma$ with $c$ connected components, it suffices to test $|E|-|V|+c$ fundamental-cycle Bargmann invariants. In particular, if $\Gamma$ is a forest, the family is necessarily set-imaginarity-free. While the fundamental-cycle criterion limits the number of invariants to be tested, the simple-cycle criterion facilitates the analysis of the optimal detection order. These are two distinct optimization problems.

\begin{remark}If the support graph $\Gamma$ of a pure-state family $\vec{\rho}$ is complete, then $\vec{\rho}$ is set-imaginarity-free if and only if $\rIm\Delta_{1ij}=0$ for all $2\leq i<j\leq n$. Indeed, choosing the star centered at vertex $1$ as a spanning tree, every fundamental cycle is a triangle $(1,i,j,1)$, and the result follows from Proposition~\ref{pro:cycle-criterion}. Moreover, for any simple cycle $C=(i_1,\ldots,i_k,i_1)$ with $k\geq4$, we have~\cite{suppl-ChienWaldron2016}
	\begin{equation}
		\Delta(C)=
		\frac{\displaystyle\prod_{m=2}^{k-1}\Delta_{i_1i_mi_{m+1}}}
		{\displaystyle\prod_{m=3}^{k-1}|G_{i_1i_m}|^2}.
		\label{eq:cycle-triangulation}
	\end{equation}
	Since the denominator is strictly positive, all higher-order simple-cycle Bargmann phases are determined by third-order Bargmann phases.
\end{remark}

\subsection{Simultaneous Unitary Equivalence and Realification}\label{sm:subsec:suer}

For general mixed-state families, the Gram-matrix approach described above is no longer directly applicable. To investigate the completeness of the trace-word criterion, it is necessary to distinguish between simultaneous unitary equivalence to the complex conjugate family and the existence of a common real representation. We first establish the connections between these two conditions and antiunitary symmetries for arbitrary finite families of density operators, and then specialize to the case of two Hermitian matrices.

Two families of density operators $\vec{\rho}=(\rho_1,\ldots,\rho_n)$ and $\vec{\sigma}=(\sigma_1,\ldots,\sigma_n)$ are said to be simultaneously unitarily equivalent if there exists a unitary operator $U$ such that $U\rho_jU^\dagger=\sigma_j$ for every $j$. It is known that two finite families of density operators are simultaneously unitarily equivalent if and only if their corresponding trace-word invariants coincide for all lengths and all index sequences~\cite{suppl-Oszmaniec2024}. This characterization leads to the following lemma.

\begin{lemma}\label{lem:trace-reality-unitary-equivalence}
	Let $\vec{\rho}=(\rho_1,\ldots,\rho_n)$ be a finite family of density operators on $\mathbb C^d$. Then the following statements are equivalent:
	\begin{enumerate}[label=\upshape(\roman*)]
		\item All trace-word invariants of $\vec{\rho}$ are real.
		\item $\vec{\rho}$ and its complex conjugate $\overline{\vec{\rho}}=(\overline{\rho_1},\ldots,\overline{\rho_n})$ are simultaneously unitarily equivalent.
		\item There exists an antiunitary operator $\Theta$ such that $\Theta\rho_j\Theta^{-1}=\rho_j$ for every $j$.
	\end{enumerate}
\end{lemma}

\begin{proof}
	(i)$\Leftrightarrow$(ii). For every index sequence $(i_1,\ldots,i_k)$, we have $\tr(\overline{\rho_{i_1}}\cdots\overline{\rho_{i_k}})=\overline{\tr(\rho_{i_1}\cdots\rho_{i_k})}$. Hence, all trace-word invariants of $\vec{\rho}$ are real if and only if $\vec{\rho}$ and $\overline{\vec{\rho}}$ have identical trace-word invariants of all lengths. The equivalence follows from the trace-word characterization of simultaneous unitary equivalence~\cite{suppl-Oszmaniec2024}.
	
	(ii)$\Rightarrow$(iii). Suppose that there exists a unitary operator $U$ such that $U\rho_jU^\dagger=\overline{\rho_j}$ for every $j$. Let $\mathcal K$ denote complex conjugation in the reference basis, and define the antiunitary operator $\Theta=U^\dagger\mathcal K$. Since $\mathcal K\rho_j\mathcal K=\overline{\rho_j}$, we obtain $\Theta\rho_j\Theta^{-1}=U^\dagger\overline{\rho_j}U=\rho_j$.
	
	(iii)$\Rightarrow$(ii). Suppose that there exists an antiunitary operator $\Theta$ satisfying $\Theta\rho_j\Theta^{-1}=\rho_j$ for every $j$. Since the composition of two antiunitary operators is unitary, $U=\mathcal K\Theta$ is a unitary operator. Consequently, $U\rho_jU^\dagger=\mathcal K\Theta\rho_j\Theta^{-1}\mathcal K=\overline{\rho_j}$, which establishes simultaneous unitary equivalence between $\vec{\rho}$ and $\overline{\vec{\rho}}$.
\end{proof}

Lemma~\ref{lem:trace-reality-unitary-equivalence} shows that the reality of all trace-word invariants is equivalent to the existence of a common antiunitary symmetry. However, simultaneous realification requires a stronger condition, namely, the existence of a common antiunitary symmetry whose square is the identity. An antiunitary operator $C$ satisfying $C^2=I$ is called a conjugation.

\begin{lemma}\label{lem:realification-conjugation}
	Let $\vec{\rho}=(\rho_1,\ldots,\rho_n)$ be a finite family of density operators on $\mathbb C^d$. Then $\vec{\rho}$ is set-imaginarity-free if and only if there exists a conjugation $C$ such that $C\rho_jC^{-1}=\rho_j$ for every $j$.
\end{lemma}

\begin{proof}
	Suppose first that $\vec{\rho}$ is set-imaginarity-free. Then there exists a unitary operator $U$ such that $U\rho_jU^\dagger$ is real for every $j$. Let $\mathcal K$ denote complex conjugation in the reference basis and define $C=U^\dagger\mathcal K U$. Since $C$ is antiunitary and $C^2=I$, it is a conjugation. Moreover, $C\rho_jC^{-1}=U^\dagger\mathcal K(U\rho_jU^\dagger)\mathcal KU=U^\dagger\overline{U\rho_jU^\dagger}U=\rho_j$, where the last equality follows from the reality of $U\rho_jU^\dagger$.
	
	Conversely, suppose that there exists a conjugation $C$ satisfying $C\rho_jC^{-1}=\rho_j$ for every $j$. Consider the real subspace $\mathcal H_C=\{x\in\mathbb C^d:Cx=x\}$. Every $z\in\mathbb C^d$ admits a unique decomposition $z=x+\rmi y$, where
	\[
	x=\frac{z+Cz}{2},\quad
	y=\frac{z-Cz}{2\rmi}
	\]
	belong to $\mathcal H_C$. Hence, $\mathbb C^d=\mathcal H_C\oplus\rmi\mathcal H_C$ as real vector spaces, and $\dim_{\mathbb R}\mathcal H_C=d$. Moreover, for any $x,y\in\mathcal H_C$, antiunitarity implies $\langle x|y\rangle=\langle Cx|Cy\rangle=\overline{\langle x|y\rangle}$, so their inner product is real. Applying the Gram--Schmidt procedure within $\mathcal H_C$ yields an orthonormal basis $\{|e_j\rangle\}_{j=1}^d$ of $\mathbb C^d$ satisfying $C|e_j\rangle=|e_j\rangle$ for every $j$. Thus, the unitary operator $U=\sum_{j=1}^d|j\rangle\langle e_j|$ satisfies $UCU^\dagger=\mathcal K$, where $\{|j\rangle\}_{j=1}^d$ is the reference basis. It follows that $\mathcal K(U\rho_jU^\dagger)\mathcal K=U(C\rho_jC^{-1})U^\dagger=U\rho_jU^\dagger$. Hence, all $U\rho_jU^\dagger$ are real, and $\vec{\rho}$ is set-imaginarity-free.
\end{proof}

Combining Lemmas~\ref{lem:trace-reality-unitary-equivalence} and~\ref{lem:realification-conjugation}, we see that the completeness of the trace-word criterion is equivalent to whether the existence of a common antiunitary symmetry implies the existence of a common conjugation. Although every conjugation is antiunitary, a general antiunitary operator need not satisfy $\Theta^2=I$. Therefore, the existence of a common antiunitary symmetry alone does not establish simultaneous realification. Conversely, the existence of a common antiunitary symmetry with $\Theta^2\neq I$ does not by itself exclude simultaneous realification, since another common antiunitary symmetry may be a conjugation. This distinction is essential for establishing the incompleteness of the trace-word criterion.

For two Hermitian matrices, the above conditions can be formulated in terms of two closely related notions in matrix theory: unitary equivalence to the transpose (UET) and unitary equivalence to a complex symmetric matrix (UECSM). A matrix $T\in M_d(\mathbb C)$ is said to be UET if there exists a unitary matrix $W$ such that $WTW^\dagger=T^T$, and UECSM if there exists a unitary matrix $U$ such that $(UTU^\dagger)^T=UTU^\dagger$. Given two Hermitian matrices $A,B\in M_d(\mathbb C)$, we associate them with the complex matrix $T=A+\rmi B$. The following two lemmas establish the connections between these matrix-theoretic notions and simultaneous realification.

\begin{lemma}\label{uet}
	Let $A,B\in M_d(\mathbb C)$ be Hermitian matrices and let $T=A+\rmi B$. Then the following statements are equivalent:
	\begin{enumerate}[label=\upshape(\roman*)]
		\item $\rIm\tr[w(A,B)]=0$ for every word $w$ in two letters.
		\item $T$ is UET.
	\end{enumerate}
\end{lemma}

\begin{proof}
	(i)$\Rightarrow$(ii). Since $A$ and $B$ are Hermitian, $A^T=\overline A$ and $B^T=\overline B$. Hence, $\tr[w(A^T,B^T)]=\overline{\tr[w(A,B)]}$ for every word $w$. If (i) holds, the corresponding trace words of $(A,B)$ and $(A^T,B^T)$ coincide. Recall that Specht's criterion~\cite{suppl-Specht1940} states that two matrices $T$ and $S$ are unitarily equivalent if and only if $\tr[v(T,T^\dagger)]=\tr[v(S,S^\dagger)]$ for every word $v$. Since $T=A+\rmi B$, $T^\dagger=A-\rmi B$, $T^T=A^T+\rmi B^T$, and $(T^T)^\dagger=A^T-\rmi B^T$, expansion of the matrix products gives
	\[
	\begin{aligned}
		\tr[v(T,T^\dagger)]
		&=\sum_w c_w\tr[w(A,B)],\\
		\tr[v(T^T,(T^T)^\dagger)]
		&=\sum_w c_w\tr[w(A^T,B^T)],
	\end{aligned}
	\]
	where the coefficients $c_w\in\mathbb C$ are identical in both expansions. The corresponding traces are equal, so Specht's criterion yields a unitary matrix $W$ satisfying $WTW^\dagger=T^T$. Hence, $T$ is UET.
	
	(ii)$\Rightarrow$(i). Suppose that $WTW^\dagger=T^T$ for some unitary matrix $W$. Since $A=(T+T^\dagger)/2$ and $B=(T-T^\dagger)/(2\rmi)$, we obtain $WAW^\dagger=[T^T+(T^\dagger)^T]/2=A^T$ and $WBW^\dagger=[T^T-(T^\dagger)^T]/(2\rmi)=B^T$. Since $A$ and $B$ are Hermitian, $A^T=\overline A$ and $B^T=\overline B$. Consequently, $\tr[w(A,B)]=\tr[w(A^T,B^T)]=\overline{\tr[w(A,B)]}$ for every word $w$, proving (i).
\end{proof}

\begin{lemma}\label{lem:UECSM}
	Let $A,B\in M_d(\mathbb C)$ be Hermitian matrices and let $T=A+\rmi B$. Then $T$ is UECSM if and only if $A$ and $B$ are simultaneously realifiable.
\end{lemma}

\begin{proof}
	Suppose first that $T$ is UECSM. Then there exists a unitary matrix $U\in U(d)$ such that $S=UTU^\dagger$ satisfies $S^T=S$. Let $A'=UAU^\dagger$ and $B'=UBU^\dagger$. Since $A'$ and $B'$ are Hermitian and $S=A'+\rmi B'$, we have $A'=(S+S^\dagger)/2$ and $B'=(S-S^\dagger)/(2\rmi)$. Since $S^T=S$, it follows that $S^\dagger=\overline S$, and hence $A'=(S+\overline S)/2=\rRe S$ and $B'=(S-\overline S)/(2\rmi)=\rIm S$. Both $\rRe S$ and $\rIm S$ are real matrices, showing that $A$ and $B$ are simultaneously realifiable.
	
	Conversely, suppose that $A$ and $B$ are simultaneously realifiable. Then there exists a unitary matrix $U$ such that $A'=UAU^\dagger$ and $B'=UBU^\dagger$ are real. Since they are also Hermitian, both are real symmetric. Therefore, $(UTU^\dagger)^T=(A'+\rmi B')^T=A'+\rmi B'=UTU^\dagger$. Hence, $T$ is UECSM.
\end{proof}

Combining Lemmas~\ref{uet} and~\ref{lem:UECSM}, we conclude that, for a two-state family $\vec{\rho}=(\rho_1,\rho_2)$, the reality of all trace-word invariants is equivalent to the matrix $T=\rho_1+\rmi\rho_2$ being UET, whereas the existence of a common real representation is equivalent to $T$ being UECSM. Consequently, the completeness of the trace-word criterion for two-state families can be investigated through the relationship between UET and UECSM matrices.

Together with the antiunitary characterization for arbitrary finite families, these results provide the mathematical framework for establishing the completeness and incompleteness of the trace-word criterion in the subsequent sections.

\subsection{Two-State Support Reduction and Simultaneous Realification}\label{sm:subsec:tssrsr}
Lemma III.5 of Ref.~\cite{suppl-LiWagnerZhang2026} asserts that every pair of density operators is set-imaginarity-free. However, this assertion does not hold for arbitrary mixed states in dimensions $d\geq3$. To see this, consider the qutrit density operators
\begin{equation}
	A_0=\operatorname{diag}\left(\frac16,\frac13,\frac12\right),\quad
	B_0=\frac{I_3}{3}+\frac1{12}
	\begin{pmatrix}
		0&1&-\rmi\\
		1&0&1\\
		\rmi&1&0
	\end{pmatrix}.
\end{equation}
Both are positive definite with unit trace, since the eigenvalues of $B_0$ are $(4-\sqrt3)/12$, $1/3$, and $(4+\sqrt3)/12$. A direct calculation yields
\begin{equation}
	\tr(A_0B_0A_0^2B_0^2)
	=\frac{31}{3888}+\frac{\rmi}{186624}.
\end{equation}
The nonzero imaginary part excludes simultaneous realification, since every trace word of simultaneously realifiable Hermitian matrices is real.

For any $d>3$, the full-rank density operators $A_d=(1-s)A_0\oplus sI_{d-3}/(d-3)$ and $B_d=(1-s)B_0\oplus sI_{d-3}/(d-3)$, with $0<s<1$, satisfy
\begin{equation}
	\operatorname{Im}\tr(A_dB_dA_d^2B_d^2)
	=\frac{(1-s)^6}{186624}\neq0.
\end{equation}
Thus, in every dimension $d\geq3$, there exist pairs of full-rank density operators that are not simultaneously realifiable.

We next clarify why the qubit-reduction argument invoked in the proof of Corollary III.6 of Ref.~\cite{suppl-LiWagnerZhang2026} does not extend from pure states to arbitrary mixed states. The essential distinction is between the linear span of density operators in the operator space and their joint support in the underlying Hilbert space.

For a density operator $\rho$, let $\supp(\rho)=(\ker\rho)^\perp$. Since $\rho_1,\rho_2\geq0$, we have $\ker(\rho_1+\rho_2)=\ker\rho_1\cap\ker\rho_2$, as follows immediately from $\langle v|\rho_i|v\rangle=\|\sqrt{\rho_i}|v\rangle\|^2$. Consequently, the smallest common supporting subspace is
\begin{equation}
	\mK_{\min}=\supp(\rho_1)+\supp(\rho_2)=\supp(\rho_1+\rho_2),
\end{equation}
with $\dim\mK_{\min}=r(\rho_1+\rho_2)$. The following proposition characterizes precisely when a common lossless qubit reduction is possible.

\begin{pro}
	Let $d\geq2$ and $\rho_1,\rho_2\in\mD(\mathbb C^d)$. There exist a common isometric embedding $V:\mathbb C^2\to\mathbb C^d$ and qubit density operators $\sigma_1,\sigma_2$ satisfying $\rho_i=V\sigma_iV^\dagger$ for $i=1,2$ if and only if $r(\rho_1+\rho_2)\leq2$.
\end{pro}

\begin{proof}
	\emph{Necessity.} Suppose that $\rho_i=V\sigma_iV^\dagger$ for $i=1,2$, where $V:\mathbb C^2\to\mathbb C^d$ is an isometry. Then $\rho_1+\rho_2=V(\sigma_1+\sigma_2)V^\dagger$, and hence $r(\rho_1+\rho_2)\leq r(V)=2$.
	
	\emph{Sufficiency.} Suppose that $r(\rho_1+\rho_2)\leq2$. Since $\dim\mK_{\min}=r(\rho_1+\rho_2)$, there exists a two-dimensional subspace $\mK\subseteq\mathbb C^d$ containing $\mK_{\min}$. Choose an isometry $V:\mathbb C^2\to\mathbb C^d$ such that $V(\mathbb C^2)=\mK$. Since $V^\dagger V=I_2$, the operator $P=VV^\dagger$ satisfies $P^\dagger=P$ and $P^2=P$, and is therefore the orthogonal projection onto $\mK$. Since $\supp(\rho_i)\subseteq\mK_{\min}\subseteq\mK$, we have $P\rho_i=\rho_iP=\rho_i$ for $i=1,2$.
	
	Define $\sigma_i=V^\dagger\rho_iV$. For any $x\in\mathbb C^2$, we have $x^\dagger\sigma_ix=(Vx)^\dagger\rho_i(Vx)\geq0$, so $\sigma_i\geq0$. Moreover, $\tr(\sigma_i)=\tr(V^\dagger\rho_iV)=\tr(\rho_iP)=\tr(\rho_i)=1$. Thus, $\sigma_i$ is a qubit density operator. Finally, $V\sigma_iV^\dagger=VV^\dagger\rho_iVV^\dagger=P\rho_iP=\rho_i$, which completes the proof.
\end{proof}

For two pure states, $r(\rho_1+\rho_2)\leq r(\rho_1)+r(\rho_2)=2$, so the common qubit reduction is always possible. For mixed states, however, the joint support may have dimension as large as $d$, even though the linear span of the two density operators has dimension at most two. In particular, the full-rank counterexamples constructed above cannot admit a common lossless qubit reduction. Nevertheless, the failure of qubit reduction does not itself imply the failure of simultaneous realification, as any pair of full-rank diagonal qutrit states illustrates.


\section{Optimal Detection Order for Pure-State Families}
\label{sec:pure_state_detection}


We establish that Bargmann invariants of order at most $d+1$ completely characterize set imaginarity for arbitrary finite families of pure states on $\mathbb C^d$, and that this uniform bound is optimal. Let $\vec{\rho}=(\rho_1,\ldots,\rho_n)$, where $\rho_j=|\psi_j\rangle\langle\psi_j|$, and let $G=(\langle\psi_i|\psi_j\rangle)$ be the Gram matrix with support graph $\Gamma$. For an oriented simple cycle $C=(i_1,\ldots,i_k,i_1)$, its cycle product is
\begin{equation}
	\Delta(C)=\prod_{r=1}^{k}G_{i_ri_{r+1}}=\tr(\rho_{i_1}\cdots\rho_{i_k}),\quad i_{k+1}=i_1.
	\label{eq:pure_cy{pro:cycle-criterion}cle_product}
\end{equation}
By Proposition~\ref{pro:cycle-criterion}, the family is set-imaginarity-free if and only if every simple-cycle product is real. The key is therefore to exploit $\operatorname{rank}(G)\leq d$ to control chordless cycles.

\begin{lemma}\label{fen}
	If a simple cycle $C$ contains a chord $\{a,b\}$ dividing it into shorter cycles $C_1,C_2$, then, with compatible orientations,
	\begin{equation}
		\Delta(C)=\frac{\Delta(C_1)\Delta(C_2)}{|G_{ab}|^2}.
		\label{factory}
	\end{equation}
	In particular, the reality of $\Delta(C_1)$ and $\Delta(C_2)$ implies that of $\Delta(C)$.
\end{lemma}
\begin{proof}
	Let $P$ and $Q$ be the oriented products along the two paths from $a$ to $b$ and from $b$ to $a$, respectively. Then $\Delta(C)=PQ$, while $\Delta(C_1)=PG_{ba}$ and $\Delta(C_2)=G_{ab}Q$. Hence $\Delta(C_1)\Delta(C_2)=\Delta(C)|G_{ab}|^2$, and $G_{ab}\neq0$ because the chord belongs to the support graph.
\end{proof}

Thus it suffices to control chordless cycles. The need for orders above three is already visible for four pure qutrit states:
\bea
|\psi_1\rangle=(1,0,0)^T,~ |\psi_2\rangle&=(1,1,1)^T/\sqrt3,~
|\psi_3\rangle=(0,1,0)^T,~ |\psi_4\rangle&=(1,\rmi,-1-\rmi)^T/2.
\label{eq:qutrit_four_cycle}
\eea
Here $G_{13}=G_{24}=0$, and the support graph is the chordless four-cycle $(1,2,3,4,1)$. Every third-order Bargmann invariant is real (those with distinct indices vanish), but $\Delta_{1234}=\rmi/12\notin\mathbb R$. Hence third-order invariants do not suffice for this family.

\begin{lemma}\label{lem:maximal_chordless_cycle}
	Every chordless cycle in the support graph of a pure-state family on $\mathbb C^d$ has length at most $d+2$.
\end{lemma}
\begin{proof}
	Let $C=(1,\ldots,m,1)$ be a chordless cycle with $m\geq4$. Deleting vertex $m$ gives an induced path, whose Gram principal submatrix $H$ is an $(m-1)\times(m-1)$ Hermitian tridiagonal matrix with all adjacent off-diagonal entries nonzero. For $x\in\ker H$, the equations $Hx=0$ determine $x_2,\ldots,x_{m-1}$ successively from $x_1$, so $\dim\ker H\leq1$. Consequently, $m-2\leq\operatorname{rank}(H)\leq\operatorname{rank}(G)\leq d$, giving $m\leq d+2$. The claim is immediate for triangles.
\end{proof}

\begin{pro}\label{quditpurechordlesscycle}
	For a chordless cycle $C$ of length $d+2$ in the support graph of a pure-state family on $\mathbb C^d$, one has $\Delta(C)\in\mathbb R$.
\end{pro}
\begin{proof}
	Set $m=d+2$ and relabel the cycle as $(1,\ldots,m,1)$. Write $a_j=G_{j,j+1}$ for $1\leq j<m$ and $a_m=G_{m,1}$. The corresponding $m\times m$ Gram principal submatrix is cyclic tridiagonal, with $a_j\neq0$, and has rank at most $d=m-2$. Hence its $(m-1)\times(m-1)$ minor obtained by deleting row $1$ and column $2$ vanishes. Expanding this minor along its first column gives
	\begin{equation}
		0=\overline{a_1}D_{m-2}+(-1)^m\prod_{j=2}^{m}a_j,
		\label{eq:cycle_minor_expansion}
	\end{equation}
	where $D_{m-2}=\det G[\{3,\ldots,m\},\{3,\ldots,m\}]\geq0$ is a principal minor. Multiplying by $a_1$, we obtain
	\begin{equation}
		\Delta(C)=\prod_{j=1}^{m}a_j=(-1)^{m+1}|a_1|^2D_{m-2}\in\mathbb R.
		\label{eq:maximal_cycle_real_product}
	\end{equation}
\end{proof}

The two results show that chordless cycles longer than $d+2$ cannot occur, while those of length $d+2$ have real cycle products. We now obtain the optimal bound.

\begin{theorem}\label{thm:pure_state_optimal_detection}
	For any finite family $\vec{\rho}=(\rho_1,\ldots,\rho_n)$ of pure states on $\mathbb C^d$, $d\geq2$, the following are equivalent:
	\begin{enumerate}[label=\upshape(\roman*)]
		\item $\vec{\rho}$ is set-imaginarity-free;
		\item $\rIm\Delta_w(\vec{\rho})=0$ for every word $w$ with $3\leq|w|\leq d+1$.
	\end{enumerate}
	Moreover, the uniform bound $d+1$ is optimal.
\end{theorem}
\begin{proof}
	\textit{Necessity.---} If a single unitary makes every state real, unitary invariance of the trace makes every $\Delta_w(\vec{\rho})$ real.
	
	\textit{Sufficiency.---} Suppose all invariants of order at most $d+1$ are real. We show by induction on its length $m$ that every simple cycle has a real product. This is immediate for $m\leq d+1$. At $m=d+2$, a chordless cycle has a real product by Proposition~\ref{quditpurechordlesscycle}; a cycle with a chord decomposes into shorter cycles by Lemma~\ref{fen}. For $m>d+2$, Lemma~\ref{lem:maximal_chordless_cycle} excludes chordless cycles, and Lemma~\ref{fen} reduces every cycle to two shorter ones. The induction and Proposition~\ref{pro:cycle-criterion} therefore imply that $\vec{\rho}$ is set-imaginarity-free.
	
	\textit{Optimality.---} Set $m=d+1$ and let $A_m$ be the Hermitian weighted adjacency matrix of the $m$-cycle, defined by $(A_m)_{j,j+1}=(A_m)_{j+1,j}=1$ for $1\leq j<m$, $(A_m)_{m,1}=\rmi$, $(A_m)_{1,m}=-\rmi$, and all other entries zero. With $\alpha=\pi/(2m)$, the diagonal unitary $D=\operatorname{diag}(1,e^{-\rmi\alpha},\ldots,e^{-\rmi(m-1)\alpha})$ makes the forward edges of $DA_mD^\dagger$ equal to $e^{\rmi\alpha}$. Thus $DA_mD^\dagger$ is circulant, with eigenvalues $\lambda_k=2\cos((2\pi k+\pi/2)/m)$, $0\leq k<m$. Its smallest eigenvalue $\lambda_{\min}=-2\cos(\pi/(2m))$ is simple. Choose $t_0=-1/\lambda_{\min}=1/[2\cos(\pi/(2m))]$ and set
	\begin{equation}
		G_0=I_m+t_0A_m,~ G_0\geq0, ~r(G_0)=m-1=d.
		\label{eq:pure_optimal_gram}
	\end{equation}
	As $G_0$ has unit diagonal, it is the Gram matrix of $m$ normalized vectors in $\mathbb C^d$.
	
	For an arbitrary word $w=(i_1,\ldots,i_k)$ with $k<m$, its Bargmann invariant is $\Delta_w=\prod_{r=1}^{k}(G_0)_{i_ri_{r+1}}$, where $i_{k+1}=i_1$. If a factor vanishes, the product is zero. Otherwise, deleting consecutive repetitions yields a closed walk on the $m$-cycle with $p$ forward and $q$ backward steps, where $p+q\leq k<m$. Closure implies $p-q\equiv0\pmod m$, and thus $p=q$. In the uniform-phase gauge, the product is therefore real, $\Delta_w=t_0^{p+q}e^{\rmi\alpha(p-q)}=t_0^{p+q}$. This also covers words with repeated labels. Yet the full oriented cycle has
	\begin{equation}
		\Delta_{12\cdots m}=(G_0)_{12}\cdots(G_0)_{m,1}=\rmi t_0^m\notin\mathbb R.
		\label{eq:pure_optimal_nonreal_invariant}
	\end{equation}
	Hence no uniform bound below $m=d+1$ is sufficient.
\end{proof}


\section{Complete Dimension--Cardinality Classification}
\label{sec:complete_classification}


The complete dimension--cardinality classification requires both completeness results and explicit incompleteness counterexamples. In this section, we establish completeness in the relevant regimes; the complementary counterexamples are constructed in Sec.~\ref{sec:trace_incompleteness}.  In this section, we first establish completeness for arbitrary families of qubit and qutrit states, then investigate two-state families in dimensions $d\leq7$ and three-state families in dimensions $d\leq5$. Combining these results with the counterexamples constructed previously yields the complete dimension-cardinality classification stated in the main text.

\subsection{Qutrit Families}
\label{subsec:qubit_qutrit_completeness}

We first consider quantum-state families in dimensions two and three, for which the trace-word criterion is complete independently of the number of states. For qubit families, the third-order Bargmann criterion was established in Ref.~\cite{suppl-LiWagnerZhang2026}. Writing $\rho_j=(I_2+\boldsymbol r_j\cdot\boldsymbol\sigma)/2$, we have $\rIm\tr(\rho_i\rho_j\rho_k)=\boldsymbol r_i\cdot(\boldsymbol r_j\times\boldsymbol r_k)/4$. Thus, the reality of all third-order Bargmann invariants is equivalent to the Bloch vectors lying in a common plane through the origin, which characterizes simultaneous realification.

For qutrit families, such a simple Bloch-vector characterization is unavailable. Instead, we establish completeness through the structure of common antiunitary symmetries. We first prove a general reduction lemma, which will also be used to analyze three-state families in dimensions four and five.

\begin{lemma}\label{lem:spectral_reduction}
	Let $A_1,\ldots,A_n\in M_d(\mathbb C)$ be Hermitian matrices admitting a common antiunitary symmetry $\Theta$, i.e., $\Theta A_j=A_j\Theta$ for every $j$. If the restrictions of $A_1,\ldots,A_n$ to $E_{-1}=\ker(\Theta^2+I_d)$ can be simultaneously realified, then the entire family can be simultaneously realified on $\mathbb C^d$.
\end{lemma}

\begin{proof}
	By Lemma~\ref{lem:realification-conjugation}, it suffices to construct an antiunitary operator $C$ commuting with all the $A_j$ and satisfying $C^2=I_d$. Since $\Theta^2$ commutes with every $A_j$, each eigenspace $E_\lambda=\ker(\Theta^2-\lambda I_d)$ is invariant under all the $A_j$. As these matrices are Hermitian, the eigenspaces are also common reducing subspaces. Moreover, the antilinearity of $\Theta$ implies $\Theta E_\lambda=E_{\overline{\lambda}}$. Thus,
	\begin{equation*}
		\mathbb C^d=E_1\oplus E_{-1}\oplus
		\bigoplus_{\substack{\lambda\in\operatorname{spec}(\Theta^2)\\ \rIm\lambda>0}}
		(E_\lambda\oplus E_{\overline{\lambda}}).
		\label{eq:antiunitary_spectral_decomposition}
	\end{equation*}
	
	Since $\Theta E_{\pm1}=E_{\pm1}$, we may restrict $\Theta$ to these subspaces. On $E_1$, we have $\Theta^2=I$, so the restriction $\Theta|_{E_1}$ is already a conjugation commuting with all the restricted matrices. On $E_{-1}$, however, $\Theta^2=-I$, so $\Theta$ itself is not a conjugation. By assumption, the restricted matrices can be simultaneously realified. Hence, Lemma~\ref{lem:realification-conjugation} ensures that there exists a conjugation $C_{-1}$ on $E_{-1}$ commuting with all the restricted matrices. For each nonreal eigenvalue $\lambda$ with $\rIm\lambda>0$, define
	\begin{equation*}
		C_\lambda(v+w)=\Theta v+\Theta^{-1}w,
		\quad v\in E_\lambda,~w\in E_{\overline{\lambda}}.
		\label{eq:paired_conjugation}
	\end{equation*}
	Since $\Theta$ exchanges $E_\lambda$ and $E_{\overline{\lambda}}$, the operator $C_\lambda$ is antiunitary and satisfies $C_\lambda^2(v+w)=v+w$. Moreover, both $\Theta$ and $\Theta^{-1}$ commute with every $A_j$, so $C_\lambda$ commutes with their restrictions to the paired subspace.
	
	Taking the orthogonal direct sum $C=\Theta|_{E_1}\oplus C_{-1}\oplus\bigoplus_{\rIm\lambda>0}C_\lambda$, we obtain an antiunitary involution satisfying $CA_j=A_jC$ for all $j$. By Lemma~\ref{lem:realification-conjugation}, the matrices $A_1,\ldots,A_n$ can be simultaneously realified.
\end{proof}

Lemma~\ref{lem:spectral_reduction} shows that any obstruction to simultaneous realification must arise from the subspace $E_{-1}$, where the common antiunitary symmetry satisfies $\Theta^2=-I$. On this subspace, the condition $\Theta^2=-I$ implies that every $\Theta$-invariant complex subspace has even dimension. In particular, $E_{-1}$ has even dimension, and every eigenvalue of a Hermitian operator commuting with $\Theta$ has even multiplicity.

To see this, let $v\in E_{-1}$. Antiunitarity gives $\langle\Theta v|\Theta^2v\rangle=\langle\Theta v|v\rangle$, while $\Theta^2v=-v$, implying $\langle\Theta v|v\rangle=0$. Thus, $v$ and $\Theta v$ are orthogonal. If $Av=av$ for a Hermitian operator $A$ commuting with $\Theta$, then $A\Theta v=\Theta Av=a\Theta v$, since $a\in\mathbb R$. Hence every eigenspace of $A$ is invariant under $\Theta$ and contains orthogonal pairs $v,\Theta v$. Repeating this construction on their invariant orthogonal complements shows that each eigenspace has even dimension. In particular, $\dim_{\mathbb C}E_{-1}$ is even.

\begin{pro}\label{prop:qutrit_completeness}
	Let $\vec{\rho}=(\rho_1,\ldots,\rho_n)$ be a family of density operators on $\mathbb C^3$, where $n\geq2$. Then $\vec{\rho}$ is set-imaginarity-free if and only if every trace-word invariant of $\vec{\rho}$ is real. Consequently, the trace-word criterion is complete for arbitrary qutrit families.
\end{pro}

\begin{proof}
	The necessity follows from the unitary invariance of the trace. Conversely, suppose that every trace word in $\rho_1,\ldots,\rho_n$ is real. By Lemma~\ref{lem:trace-reality-unitary-equivalence}, there exists a common antiunitary symmetry $\Theta$ satisfying $\Theta\rho_j=\rho_j\Theta$ for every $j$.
	
	Set $R=\Theta^2$ and $E_{-1}=\ker(R+I_3)$. Since $\Theta^2=-I$ on $E_{-1}$, the dimension of this subspace must be even. As the total Hilbert-space dimension is three, we have
	\[
	\dim_{\mathbb C}E_{-1}\in\{0,2\}.
	\]
	If $E_{-1}=\{0\}$, Lemma~\ref{lem:spectral_reduction} immediately gives a common real representation.
	
	Suppose that $\dim_{\mathbb C}E_{-1}=2$. Since each restriction $\rho_j|_{E_{-1}}$ is Hermitian and commutes with $\Theta|_{E_{-1}}$, Kramers degeneracy requires all its eigenvalues to have even multiplicity. In a two-dimensional space, this is possible only if both eigenvalues coincide, so $\rho_j|_{E_{-1}}=a_jI_2$ for some $a_j\in\mathbb R$. Thus, all the restrictions are simultaneously real, and Lemma~\ref{lem:spectral_reduction} completes the proof.
\end{proof}

\subsection{Three-State Families in Dimensions $d\leq5$}
\label{subsec:three_state_completeness}

The qutrit argument relies on the fact that $\dim_{\mathbb C}E_{-1}\leq2$, which forces every restricted Hermitian matrix to be a scalar multiple of the identity. In dimensions four and five, however, $E_{-1}$ may be four-dimensional, and this argument no longer applies. The following lemma shows that any three Hermitian matrices admitting a common antiunitary symmetry with square $-I$ can nevertheless be simultaneously realified in this case.

\begin{lemma}\label{lem:quaternionic_three_real}
	Let $m\in\{2,4\}$ and let $A_1,A_2,A_3\in M_m(\mathbb C)$ be Hermitian matrices. Suppose that there exists an antiunitary operator $\Theta$ satisfying
	\[
	\Theta^2=-I_m,~
	\Theta A_j=A_j\Theta,
	\quad j=1,2,3.
	\]
	Then $A_1,A_2,A_3$ admit a common real representation.
\end{lemma}

\begin{proof}
	We consider the cases $m=2$ and $m=4$ separately.
	
	\textit{Case I: $m=2$.---} Since each $A_j$ is Hermitian and commutes with an antiunitary operator satisfying $\Theta^2=-I_2$, Kramers degeneracy implies that $A_j=a_jI_2$ for some $a_j\in\mathbb R$, $j=1,2,3$. Hence all three matrices are simultaneously real in any orthonormal basis.
	
	\textit{Case II: $m=4$.---} If all three matrices are scalar, the conclusion is immediate. Otherwise, after relabeling if necessary, assume that $A_1$ is nonscalar. By Kramers degeneracy, $A_1$ has exactly two distinct eigenvalues, each of multiplicity two. Since both eigenspaces are invariant under $\Theta$, we may choose an orthonormal basis of the form $\{v,-\Theta v\}$ in each eigenspace. In this basis,
	\begin{equation}
		A_1=\operatorname{diag}(aI_2,bI_2), \quad
		\Theta=(J\oplus J)\mathcal K, \quad
		J=\begin{pmatrix}0&1\\-1&0\end{pmatrix},
		\label{eq:quaternionic_canonical_form}
	\end{equation}
	where $a,b\in\mathbb R$, $a\neq b$, and $\mathcal K$ denotes complex conjugation. The commutation relations $\Theta A_j=A_j\Theta$, together with Hermiticity, imply that
	\begin{equation}
		A_j=\begin{pmatrix}\alpha_jI_2&Q_j\\Q_j^\dagger&\beta_jI_2\end{pmatrix},~
		Q_j=\begin{pmatrix}z_j&w_j\\-\overline{w_j}&\overline{z_j}\end{pmatrix},\quad j=2,3,
		\label{eq:quaternionic_block_form}
	\end{equation}
	where $\alpha_j,\beta_j\in\mathbb R$ and $z_j,w_j\in\mathbb C$. Indeed, the diagonal blocks are scalar by Kramers degeneracy, while the off-diagonal blocks satisfy $J\overline{Q_j}J^\dagger=Q_j$.
	
	If $Q_2=Q_3=0$, all three matrices are already real. Otherwise, after interchanging $A_2$ and $A_3$ if necessary, assume that $Q_2\neq0$. Since $Q_2Q_2^\dagger=Q_2^\dagger Q_2=(|z_2|^2+|w_2|^2)I_2$, setting $q=\sqrt{|z_2|^2+|w_2|^2}>0$ and $S=Q_2/q$ gives $S\in SU(2)$. The unitary $U_1=\operatorname{diag}(S^\dagger,I_2)$ leaves $A_1$ unchanged and transforms the off-diagonal block of $A_2$ into $qI_2$. The corresponding block of $A_3$ becomes $Q=S^\dagger Q_3$, which retains the form in Eq.~\eqref{eq:quaternionic_block_form} because such matrices are closed under multiplication and Hermitian conjugation.
	
	Writing $Q=\bigl(\begin{smallmatrix}z&w\\-\overline w&\overline z\end{smallmatrix}\bigr)$, we have $QQ^\dagger=Q^\dagger Q=(|z|^2+|w|^2)I_2$, so $Q$ is normal. Its eigenvalues are $\lambda=\rRe(z)+\rmi\sqrt{(\rIm z)^2+|w|^2}$ and $\overline\lambda$. Hence there exists $T\in U(2)$ such that $TQT^\dagger=\operatorname{diag}(\lambda,\overline\lambda)$. Let $U_2=\operatorname{diag}(T,T)$. Since all $2\times2$ blocks of the transformed $A_1$ and $A_2$ are scalar, $U_2$ leaves them unchanged while diagonalizing the off-diagonal block of the transformed $A_3$.
	
	Let $P$ be the permutation matrix corresponding to the ordering $(1,3,2,4)$. Then, for $j=1,2,3$,
	\begin{equation}
		PU_2U_1A_jU_1^\dagger U_2^\dagger P^\dagger
		=M_j\oplus\overline{M_j},
		\label{eq:quaternionic_conjugate_blocks}
	\end{equation}
	where $M_1=\operatorname{diag}(a,b)$, $M_2=\bigl(\begin{smallmatrix}\alpha_2&q\\q&\beta_2\end{smallmatrix}\bigr)$, and $M_3=\bigl(\begin{smallmatrix}\alpha_3&\lambda\\\overline\lambda&\beta_3\end{smallmatrix}\bigr)$. Finally, define
	\begin{equation}
		V=\frac1{\sqrt2}
		\begin{pmatrix}I_2&I_2\\-\rmi I_2&\rmi I_2\end{pmatrix}, \quad
		V(M\oplus\overline M)V^\dagger
		=\begin{pmatrix}\rRe M&-\rIm M\\\rIm M&\rRe M\end{pmatrix}.
		\label{eq:complex_realification_formula}
	\end{equation}
	The matrix on the right is real and is symmetric whenever $M$ is Hermitian. Applying this identity to each $M_j$ shows that $U=VPU_2U_1$ simultaneously realifies $A_1,A_2,A_3$, completing the proof.
\end{proof}

Lemma~\ref{lem:quaternionic_three_real} establishes that a common quaternionic symmetry does not necessarily obstruct simultaneous realification. In particular, for three Hermitian matrices acting on a complex Hilbert space of dimension at most four, the quaternionic sector can always be equipped with a compatible real structure.

We are now in a position to establish the completeness boundary for three-state families.

\begin{pro}\label{prop:three_state_completeness}
	Let $d\geq2$. The trace-word criterion is complete for arbitrary families of three density operators on $\mathbb C^d$ if and only if $d\leq5$.
\end{pro}

\begin{proof}
	For $d=2$, completeness follows from Ref.~\cite{suppl-LiWagnerZhang2026}, while the case $d=3$ follows from Proposition~\ref{prop:qutrit_completeness}. It remains to consider $d=4,5$. Let $\rho_1,\rho_2,\rho_3\in\mS(d)$ satisfy $\rIm\tr[w(\rho_1,\rho_2,\rho_3)]=0$ for every word $w$. By Lemma~\ref{lem:trace-reality-unitary-equivalence}, there exists a common antiunitary symmetry $\Theta$ commuting with all three states. Set $R=\Theta^2$ and $E_{-1}=\ker(R+I_d)$. Since $\Theta^2=-I$ on $E_{-1}$, this subspace has even complex dimension, so $\dim_{\mathbb C}E_{-1}\in\{0,2,4\}$. If $E_{-1}=\{0\}$, Lemma~\ref{lem:spectral_reduction} gives a common real representation directly. Otherwise, Lemma~\ref{lem:quaternionic_three_real} ensures that the restrictions of the three states to $E_{-1}$ admit a common real representation. Applying Lemma~\ref{lem:spectral_reduction} again proves completeness for $d\leq5$.
	
	Conversely, for every $d\geq6$, Proposition~\ref{prop:three_state_highdim_incomplete} provides three full-rank density operators with real trace words that do not admit a common real representation. Hence the trace-word criterion is incomplete for $d\geq6$.
\end{proof}

\subsection{Two-State Families in Dimensions $d\leq7$}
\label{subsec:two_state_completeness}

For two-state families, the problem of simultaneous realification can be reformulated in terms of the unitary equivalence properties of a single complex matrix. Given two Hermitian matrices $A,B\in M_d(\mathbb C)$, define
\begin{equation}
	T=A+\rmi B.
	\label{eq:two_state_complex_matrix}
\end{equation}
As established in Lemmas~\ref{uet} and \ref{lem:UECSM}, the following equivalences hold:
\begin{equation}
	\rIm\tr[w(A,B)]=0, \forall w
	~\Longleftrightarrow
	T\text{ is UET},
	\label{eq:two_state_uet_equivalence}
\end{equation}
and
\begin{equation}
	A\text{ and }B\text{ can be simultaneously realified}
	\iff T\text{ is UECSM}.
	\label{eq:two_state_uecsm_equivalence}
\end{equation}
Here UET denotes unitary equivalence to the transpose, while UECSM denotes unitary equivalence to a complex symmetric matrix.

The relation between these two classes of matrices was investigated by Garcia and Tener~\cite{suppl-GarciaTener2012}. In particular, every UECSM matrix is UET, and the converse holds for matrices of size at most seven. Starting from dimension eight, however, there exist UET matrices that are not UECSM.

This matrix-theoretic result leads directly to the completeness boundary for two-state families.

\begin{pro}\label{lem:dimension-threshold}
	Let $d\geq2$. The trace-word criterion is complete for arbitrary pairs of density operators on $\mathbb C^d$ if and only if $d\leq7$.
\end{pro}

\begin{proof}
	Suppose first that $d\leq7$, and let $\rho_1,\rho_2\in\mS(d)$ have real trace words. By the equivalences established above, $T=\rho_1+\rmi\rho_2$ is UET. The result of Garcia and Tener~\cite{suppl-GarciaTener2012} implies that every UET matrix of size at most seven is UECSM. Hence $T$ is UECSM, and the same equivalences show that $\rho_1$ and $\rho_2$ can be simultaneously realified.
	
	For $d\geq8$, incompleteness follows directly from Proposition~\ref{prop:high_dimensional_bargmann}.
\end{proof}

Combining the preceding results establishes the dimension-cardinality classification stated in the main text: the trace-word criterion is complete precisely for $n=2$ with $d\leq7$, $n=3$ with $d\leq5$, and $n\geq4$ with $d\leq3$.


\section{Optimal Detection Lengths and Bounds}
\label{sec:optimal_detection_lengths}


Having established the completeness of the trace-word criterion in the preceding section, we now investigate the optimal detection length in the regimes where the criterion is complete. We first establish a universal lower bound for arbitrary dimensions, then determine the optimal detection lengths for qubit and qutrit families and derive bounds in higher dimensions.

\subsection{A Universal Lower Bound in Arbitrary Dimensions}
\label{subsec:universal_lower_bound}

We now establish a dimension-dependent lower bound on the optimal detection length. In contrast to the pure-state case, where the optimal uniform detection order is $d+1$, general state families require trace words of length at least $2d$ in the worst case. The following construction establishes this lower bound using only two full-rank density operators.

\begin{pro}\label{prop:cycle_twostate_all_d}
	For every $d\geq3$, there exist two full-rank density operators $\rho_d,\sigma_d\in\mS(d)$ such that
	\begin{equation}
		\rIm\tr[w(\rho_d,\sigma_d)]=0
		~\text{for all }|w|<2d,
		\label{eq:all_short_words_real}
	\end{equation}
	whereas
	\begin{equation}
		\rIm\tr
		(\rho_d^{d-1}\sigma_d\rho_d\sigma_d^{d-1})
		\neq0.
		\label{eq:nonreal_word_2d}
	\end{equation}
	Moreover, $\rho_d$ has a nondegenerate spectrum. Consequently, for every $d\geq3$ and $n\geq2$,
	\begin{equation}
		L_{d,n}\geq2d,~
		L_{d,n}^{\mathrm{nd}}\geq2d.
		\label{eq:universal_lower_bound_sm}
	\end{equation}
\end{pro}

\begin{proof}
	Fix $d\geq3$ and let $H(\theta)=\operatorname{diag}(h_0,\ldots,h_{d-1})$, where $h_j=\cos(\theta+2\pi j/d)$ for $0\leq j<d$. Define a Hermitian matrix $K$ by $K_{j,j+1}=K_{j+1,j}=1$ for $0\leq j\leq d-2$, $K_{d-1,0}=\rmi$, $K_{0,d-1}=-\rmi$, and all remaining entries zero. Both $H(\theta)$ and $K$ are traceless.
	
	We first show that $\tr[w(H,K)]$ is real whenever the word $w$ contains fewer than $d$ factors of $K$. In the matrix-entry expansion, each nonzero summand corresponds to a closed walk on the cycle graph, with real factors contributed by $H$. Let $q$ be the number of factors of $K$, and let $a,b$ count traversals of the exceptional edge in the two orientations. Closedness implies that the net index displacement along the remaining edges is $(d-1)(a-b)$. Since there are $q-a-b$ such edges, we obtain $q\geq(d-1)|a-b|+a+b$. If $q<d$, this forces $a=b$, so the exceptional-edge phase is $\rmi^a(-\rmi)^b=1$. Thus every nonzero summand is real.
	
	We next show that the same conclusion holds whenever $w$ contains fewer than $d$ factors of $H$. Set $\phi=\pi/(2d)$ and $U=\operatorname{diag}(e^{-\rmi j\phi})_{j=0}^{d-1}$. Since $U$ commutes with $H(\theta)$, replacing $K$ by $C=UKU^\dagger$ leaves every trace word unchanged. The matrix $C$ is circulant, with $C_{j,j+1}=e^{\rmi\phi}$ and $C_{j+1,j}=e^{-\rmi\phi}$, where indices are understood modulo $d$. For a word containing $p$ factors of $H$ and $q$ factors of $K$, write $F(\theta)=\tr[w(H(\theta),C)]$. Let $P|j\rangle=|j-1\rangle$ and     $R|j\rangle=|-j\rangle$, with indices modulo $d$. Then
	\[
	PH(\theta)P^\dagger=H(\theta+2\pi/d),
	\quad PCP^\dagger=C,
	\]
	and
	\[
	RH(\theta)R^\dagger=H(-\theta),
	\quad RCR^\dagger=\overline{C}.
	\]
	Since $H(\theta)$ is real, these identities imply
	\[
	F(\theta+2\pi/d)=F(\theta),
	\quad F(-\theta)=\overline{F(\theta)}.
	\]
	
	Writing $D=\operatorname{diag}(1,\omega,\ldots, \omega^{d-1})$, where $\omega=e^{2\pi i/d}$, we have     $H(\theta)=(e^{i\theta}D+e^{-i\theta}D^\dagger)/2$. Hence $F(\theta)$ is a trigonometric polynomial of degree at most $p$. The periodicity $F(\theta+2\pi/d)=F(\theta)$ forces all its Fourier modes to have frequencies
	divisible by $d$. If $p<d$, only the constant mode remains.
	Therefore $F(-\theta)=F(\theta)$, and the conjugation identity above implies     $F(\theta)\in\mathbb R$. Since every word of length less than $2d$ contains fewer than $d$ factors of either $H$ or $K$, we conclude that
	\begin{equation}
		\rIm\tr[w(H,K)]=0,\quad |w|<2d.
		\label{eq:short_HK_words_real}
	\end{equation}
	
	To show that this bound is optimal, consider $T(\theta)=\tr(H^{d-1}KHK^{d-1})$, where $H=H(\theta)$. Since this word contains exactly $d$ factors of $K$, the only potentially nonreal contributions arise from walks traversing the entire cycle once in either orientation. Their phase factors are $\rmi$ and $-\rmi$, respectively, giving $\rIm T(\theta)=\sum_{j=0}^{d-1}h_j^{d-1}(h_{j+1}-h_{j-1})$, with indices modulo $d$. Using $h_{j+1}-h_{j-1}=-2\sin(2\pi/d)\sin(\theta+2\pi j/d)$ and the root-of-unity identity $\sum_{j=0}^{d-1}h_j^d=d\,2^{1-d}\cos(d\theta)+c_d$, where $c_d$ is independent of $\theta$, we obtain
	\begin{equation}
		\rIm T(\theta)=-\frac{d}{2^{d-2}}
		\sin\left(\frac{2\pi}{d}\right)\sin(d\theta).
		\label{eq:cycle_trace_exact_imaginary}
	\end{equation}
	In particular, choosing $\theta=\pi/(2d)$ makes this quantity nonzero for every $d\geq3$.
	
	Fix this value of $\theta$ and define
	\begin{equation}
		\rho_d=\frac{I_d+H/4}{d},\quad
		\sigma_d=\frac{I_d+K/4}{d}.
		\label{eq:cycle_density_operators}
	\end{equation}
	Since $\tr H=\tr K=0$, $\|H\|_\infty\leq1$, and $\|K\|_\infty\leq2$, these are full-rank density operators. Every trace word of length less than $2d$ in $\rho_d,\sigma_d$ expands into a real linear combination of shorter trace words in $H,K$ and is therefore real by Eq.~\eqref{eq:short_HK_words_real}. Conversely, the word $\tr(\rho_d^{d-1}\sigma_d\rho_d\sigma_d^{d-1})$ has a unique term of total degree $2d$ in $H,K$, while all lower-degree terms have real traces. Hence
	\begin{equation}
		\rIm\tr(\rho_d^{d-1}\sigma_d\rho_d\sigma_d^{d-1})
		=-\frac{d\sin(2\pi/d)}{2^{d-2}(4d)^{2d}}\neq0.
		\label{eq:cycle_density_nonreal_trace}
	\end{equation}
	This establishes $L_{d,2}\geq2d$.
	
	Moreover, $\rho_d$ has a nondegenerate spectrum. Indeed, if $h_j=h_k$ for $\theta=\pi/(2d)$, the cosine identity implies either $j-k=md$ or $1+2(j+k)=2md$ for some integer $m$. The former gives $j=k$, while the latter is impossible by parity. Thus all $h_j$ are distinct, and so are the eigenvalues of $\rho_d$. Consequently, $L_{d,2}^{\mathrm{nd}}\geq2d$.
	
	For $n>2$, adjoin $n-2$ distinct states $\tau_j=t_j\rho_d+(1-t_j)\sigma_d$ with pairwise distinct $t_j\in(0,1)$. Every trace word of length less than $2d$ in the enlarged family is a real linear combination of trace words of the same or smaller length in the original pair, whereas the nonreal $2d$-th order invariant remains present. The real linear span also contains the nondegenerate state $\rho_d$. Therefore, $L_{d,n}\geq2d$ and $L_{d,n}^{\mathrm{nd}}\geq2d$ for every $d\geq3$ and $n\geq2$.
\end{proof}

\subsection{Exact Detection Lengths for Qubit and Qutrit Families}
\label{subsec:qubit_qutrit_detection_lengths}

For qubit families, the completeness of the third-order Bargmann criterion was established in Ref.~\cite{suppl-LiWagnerZhang2026}. Every pair of qubit states can be simultaneously realified, while all trace words of length at most two are necessarily real. The three states $\rho_a=(I_2+\sigma_a)/2$, $a=x,y,z$, satisfy $\rIm\tr(\rho_x\rho_y\rho_z)=1/4\neq0$, showing that third-order detection is optimal. Adding distinct convex combinations of these states extends the construction to any $n>3$. Consequently,
\begin{equation}
	L_{2,2}=0,\quad L_{2,n}=3,\quad n\geq3.
	\label{eq:qubit_optimal_length}
\end{equation}

For qutrit families, the exact detection length follows from the degree bound for the generators of the pure trace algebra, together with the completeness result established in the preceding section.

\begin{pro}\label{prop:qutrit_optimal_length}
	For general families of $n\geq2$ density operators on $\mathbb C^3$, the optimal trace-word detection length is $L_{3,n}=6$.
\end{pro}

\begin{proof}
	By the generation theorem for the pure trace algebra of $3\times3$ matrices~\cite{suppl-BenantiDrensky2008}, every trace word is a polynomial in trace words of length at most six. If all such generating traces of $\vec\rho$ are real, they take identical values on $\vec\rho$ and $\overline{\vec\rho}$. Consequently, every trace word satisfies $\Delta_w(\vec\rho)=\Delta_w(\overline{\vec\rho})=\overline{\Delta_w(\vec\rho)}$ and is therefore real. By Proposition~\ref{prop:qutrit_completeness}, the family can be simultaneously realified. Therefore, $L_{3,n}\leq6$.
	
	The reverse inequality follows from Proposition~\ref{prop:cycle_twostate_all_d}, which establishes that $L_{d,n}\geq2d$ for every $d\geq3$ and $n\geq2$. Taking $d=3$ gives $L_{3,n}\geq6$. Combining the two inequalities yields $L_{3,n}=6$.
\end{proof}

\addtocounter{theorem}{-1}
\begin{cor}
	\label{cor:qutrit_single}
	Let $\rho,\sigma\in\mS(3)$. Then the pair $\{\rho,\sigma\}$ is set-imaginarity-free if and only if
	\begin{equation}
		\rIm\tr(\rho\sigma\rho^2\sigma^2)=0.
	\end{equation}
\end{cor}
\addtocounter{theorem}{1}

\begin{proof}
	For any two Hermitian matrices $\rho$ and $\sigma$, every trace word in which one of the matrices occurs at most twice is real. Indeed, without loss of generality, suppose that $\sigma$ occurs at most twice. By cyclicity of the trace, the possible trace words are of the form $\tr(\rho^a)$, $\tr(\rho^a\sigma)$, or $\tr(\rho^a\sigma\rho^b\sigma)$, where $a,b\geq0$. The first two are real, while the last satisfies
	\bex
	\overline{\tr(\rho^a\sigma\rho^b\sigma)}
	=\tr(\sigma\rho^b\sigma\rho^a)
	=\tr(\rho^a\sigma\rho^b\sigma).
	\eex
	Consequently, all trace words of length at most five are real, and a potentially nonreal trace word of length six must contain exactly three occurrences of each matrix.
	
	Up to cyclic permutations, the four possible words are represented by $\tr(\rho^3\sigma^3)$, $\tr((\rho\sigma)^3)$, $\tr(\rho^2\sigma\rho\sigma^2)$, and $\tr(\rho\sigma\rho^2\sigma^2)$. The first two are real by Hermiticity and cyclicity, whereas the last two are complex conjugates, since
	\bex
	\tr(\rho^2\sigma\rho\sigma^2)=\overline{\tr(\rho\sigma\rho^2\sigma^2)}.
	\eex
	Thus, the reality of all trace words of length at most six is equivalent to $\rIm\tr(\rho\sigma\rho^2\sigma^2)=0$. The conclusion follows from Proposition~\ref{prop:qutrit_optimal_length}.
\end{proof}

The exact detection lengths in dimensions two and three reveal a qualitative difference between qubit and qutrit families. While third-order Bargmann invariants completely characterize set imaginarity for arbitrary qubit families, sixth-order invariants are necessary in general for qutrit families, even when only two states are involved.

\subsection{Optimal Ninth-Order Criterion for Two-State Ququart Families}
\label{subsec:ququart_two_state_detection}

For two-state families in dimension four, the universal lower bound established above gives $L_{4,2}\geq8$. We now show that the exact optimal detection length is nine. The proof combines a cycle-based analysis in the nondegenerate case with a simultaneous block decomposition in the degenerate case.

We first establish two trace identities associated with chordless four-cycles.

\begin{lemma}\label{lem:four-cycle-traces}
	Let $H=\operatorname{diag}(h_1,h_2,h_3,h_4)$ be a real diagonal matrix, and let $B=(b_{ij})$ be a Hermitian matrix satisfying $b_{13}=b_{24}=0$. Define $z=b_{12}b_{23}b_{34}b_{41}.$ Then
	\begin{equation}
		\rIm\tr(B^2HBH^2B)
		={}-(h_1-h_3)(h_2-h_4)
		(h_1+h_3-h_2-h_4)\rIm z,
		\label{eq:four_cycle_seventh_order}
	\end{equation}
	and
	\begin{equation}
		\rIm\tr(BHBHBH^2B)
		={}-(h_1-h_3)(h_2-h_4)
		(h_1h_3-h_2h_4)\rIm z.
		\label{eq:four_cycle_eighth_order}
	\end{equation}
\end{lemma}

\begin{proof}
	For nonnegative integers $a,b,c$, we have $\tr(BH^aBH^bBH^cB) =\sum_{i,j,k,l} h_j^ah_k^bh_l^c b_{ij}b_{jk}b_{kl}b_{li}.$ Since $b_{13}=b_{24}=0$, the only potentially nonreal contributions arise from the two orientations of the four-cycle $(1,2,3,4,1)$. All other nonzero products are real.
	
	For $(a,b,c)=(0,1,2)$, the coefficient of $\rIm z$ is $P_+-P_-$, where $P_+=h_3h_4^2+h_4h_1^2 +h_1h_2^2+h_2h_3^2$ and $P_-=h_3h_2^2+h_2h_1^2 +h_1h_4^2+h_4h_3^2.$ Direct factorization gives $P_+-P_- =-(h_1-h_3)(h_2-h_4) (h_1+h_3-h_2-h_4).$ This proves Eq.~\eqref{eq:four_cycle_seventh_order}.
	
	Similarly, for $(a,b,c)=(1,1,2)$, the coefficient of $\rIm z$ is $Q_+-Q_-$, where $Q_+=h_2h_3h_4^2+h_3h_4h_1^2 +h_4h_1h_2^2+h_1h_2h_3^2$ and $Q_-=h_4h_3h_2^2+h_3h_2h_1^2 +h_2h_1h_4^2+h_1h_4h_3^2.$ Factoring this expression yields $Q_+-Q_- =-(h_1-h_3)(h_2-h_4) (h_1h_3-h_2h_4).$ Equation~\eqref{eq:four_cycle_eighth_order} follows.
\end{proof}

\begin{pro}\label{prop:ququart_nine}
	For any two density operators $\rho,\sigma\in\mS(4)$, the following conditions are equivalent:
	\begin{enumerate}[label=\upshape(\roman*)]
		\item The pair $(\rho,\sigma)$ is set-imaginarity-free.
		\item $\rIm\tr[w(\rho,\sigma)]=0$ for every word $w$ of length at most nine.
	\end{enumerate}
	Moreover, the bound is optimal, and
	\begin{equation}
		L_{4,2}=L_{4,2}^{\mathrm{nd}}=9.
		\label{eq:ququart_exact_detection_length}
	\end{equation}
\end{pro}

\begin{proof}
	Necessity follows from the unitary invariance of the trace. Conversely, suppose that all trace words in $\rho,\sigma\in\mS(4)$ of length at most nine are real. We distinguish two cases according to the spectral properties of their real linear span.
	
	\textit{Case I: The real linear span contains a nondegenerate matrix.---} We may choose $H=\rho+t\sigma$ with four distinct eigenvalues for some $t\in\mathbb R$. Indeed, if $\sigma$ itself is nondegenerate, sufficiently large $|t|$ gives the same property. In an eigenbasis of $H$, write $H=\operatorname{diag}(h_1,h_2,h_3,h_4)$, where the $h_i$ are pairwise distinct, and $B=\sigma=(b_{ij})$. Since $\rho=H-tB$, it suffices to simultaneously realify $H$ and $B$. All their trace words of length at most nine are real by the assumption on $\rho,\sigma$.
	
	Set $\theta_{ijk}=\rIm(b_{ij}b_{jk}b_{ki})$ for $i<j<k$. For nonnegative integers $a,b,c$, expansion in the eigenbasis of $H$ gives
	\begin{equation}
		\rIm\tr(H^aBH^bBH^cB)=
		\sum_{i<j<k}
		\det\begin{pmatrix}
			h_i^a&h_j^a&h_k^a\\
			h_i^b&h_j^b&h_k^b\\
			h_i^c&h_j^c&h_k^c
		\end{pmatrix}\theta_{ijk}.
		\label{eq:triangle_trace_expansion}
	\end{equation}
	Choosing $(a,b,c)=(0,1,2),(0,1,3),(0,2,3),(1,2,3)$ yields four homogeneous equations involving trace words of lengths six through nine. Their coefficient matrix is the third compound matrix $C_3(V)$ of the Vandermonde matrix $V=(h_j^k)_{0\leq k\leq3,\,1\leq j\leq4}$. Since $\det C_3(V)=(\det V)^3=\prod_{i<j}(h_j-h_i)^3\neq0$, all $\theta_{ijk}$ vanish. Thus every triangle product in the support graph of $B$ is real.
	
	Every four-cycle containing a chord has a real cycle product, since it decomposes into two triangles. For a chordless four-cycle, relabel the vertices so that $b_{13}=b_{24}=0$ and set $z=b_{12}b_{23}b_{34}b_{41}$. By Lemma~\ref{lem:four-cycle-traces} and the assumed reality of the seventh- and eighth-order trace words, we obtain $(h_1+h_3-h_2-h_4)\rIm z=0$ and $(h_1h_3-h_2h_4)\rIm z=0$. If $\rIm z\neq0$, these identities imply that $(x-h_1)(x-h_3)=(x-h_2)(x-h_4)$, contradicting the distinctness of the eigenvalues. Hence $\rIm z=0$. Therefore, every simple cycle product is real, and a phase choice along a spanning forest yields a diagonal unitary $D$ such that $DBD^\dagger$ is real. Since $DHD^\dagger=H$, the pair $\rho,\sigma$ can be simultaneously realified.
	
	\textit{Case II: Every matrix in the real linear span has a degenerate spectrum.---} The discriminant of $\det(xI_4-\rho-t\sigma)$ vanishes identically in $t$, so the homogeneous determinantal polynomial $\det(xI_4-y\rho-z\sigma)$ has a repeated irreducible factor. By Shapiro's result on the low-dimensional Kippenhahn conjecture~\cite{suppl-Shapiro1979}, the pair admits a nontrivial common reducing subspace. Thus, after a common unitary transformation, $\rho=A_1\oplus A_2$ and $\sigma=B_1\oplus B_2$, with block sizes $2+2$ or $1+3$. In the $2+2$ case, both Hermitian pairs can be simultaneously realified. In the $1+3$ case, the scalar blocks contribute only real traces, so all trace words of length at most six in the three-dimensional blocks are real. If both blocks are nonzero, normalize them to density operators and apply Proposition~\ref{prop:qutrit_optimal_length}; if either is zero, the conclusion is immediate. Thus the pair can also be simultaneously realified in this case, proving $L_{4,2}\leq9$.
	
	\textit{Optimality.---} Consider the Hermitian matrices
	\begin{equation}
		\begin{aligned}
			X=\begin{pmatrix}
				0&1&-1&1\\
				1&0&1&1\\
				-1&1&0&1\\
				1&1&1&0
			\end{pmatrix},\quad
			Y=\begin{pmatrix}
				0&-\rmi&\rmi&-\rmi\\
				\rmi&0&-\rmi&-\rmi\\
				-\rmi&\rmi&0&-\rmi\\
				\rmi&\rmi&\rmi&0
			\end{pmatrix}.
		\end{aligned}
		\label{eq:ququart_optimal_XY}
	\end{equation}
	They satisfy $X^T=X$, $Y^T=-Y$, $Y^2=3I_4$, and $\operatorname{spec}(X)=\{-\sqrt5,-1,1,\sqrt5\}$. Hence $\rho_0=(4I_4+X)/16$ and $\sigma_0=(4I_4+Y)/16$ are full-rank density operators, with $\rho_0$ having a nondegenerate spectrum.
	
	We show that all trace words in $X,Y$ of length at most eight are real. Words containing an even number of factors of $Y$ have real traces because $X$ is real and $Y$ is purely imaginary. For an odd number of factors of $Y$, the identity $Y^2=3I_4$ and cyclicity reduce the problem to words in which successive occurrences of $Y$ are separated by positive powers of $X$. A single occurrence gives $\tr(X^aY)=0$ by transposition. With three occurrences, set $F(a,b,c)=\tr(X^aYX^bYX^cY)$, where $a,b,c\geq1$. Cyclicity and transposition imply $F(a,b,c)=F(b,c,a)=-F(c,b,a)$, so $F$ is alternating and vanishes whenever two exponents coincide. At length at most eight, $a+b+c\leq5$, forcing two positive integer exponents to coincide. Five separated occurrences of $Y$ require length at least ten. Thus all trace words of length at most eight are real, and the same holds for $\rho_0,\sigma_0$ by their affine definitions.
	
	On the other hand, direct multiplication gives $\tr(X^3YX^2YXY)=-64\rmi$. Since all lower-degree terms in the affine expansion have real traces,
	\begin{equation}
		\rIm\tr(\rho_0^3\sigma_0\rho_0^2\sigma_0\rho_0\sigma_0)
		=-\frac{64}{16^9}=-2^{-30}\neq0.
		\label{eq:ququart_ninth_order_density}
	\end{equation}
	Hence $L_{4,2}\geq9$. Since $\rho_0$ has a nondegenerate spectrum, the same construction gives $L_{4,2}^{\mathrm{nd}}\geq9$. Combining these bounds with the established upper bound yields $L_{4,2}=L_{4,2}^{\mathrm{nd}}=9$.
\end{proof}

Proposition~\ref{prop:ququart_nine} demonstrates that the universal lower bound $2d$ is not always tight. In dimension four, the optimal detection length for two-state families exceeds this lower bound by one, even when the family contains a state with a nondegenerate spectrum.

\subsection{Finite Upper Bounds for Two-State Families in Dimensions Five to Seven}
\label{subsec:two_state_higher_dimension_bounds}

By Proposition~\ref{lem:dimension-threshold}, the trace-word criterion is complete for two-state families in dimensions $d\leq7$. To obtain explicit finite detection bounds, we use results on pure trace algebras and the length of finitely generated matrix algebras. For a matrix family $\mathcal A=(A_1,\ldots,A_n)$, let $\ell(\mathcal A)$ denote the smallest integer $\ell$ such that words of length at most $\ell$, including the identity, span the generated unital algebra. By the finite unitary similarity criterion of Al'pin and Ikramov~\cite{suppl-Alpin2003}, two Hermitian families $\mathcal A$ and $\mathcal B$ with $\ell(\mathcal A),\ell(\mathcal B)\leq\ell$ are simultaneously unitarily equivalent whenever $\tr[w(\mathcal A)]=\tr[w(\mathcal B)]$ for every word $w$ of length at most $2\ell+2$.

\begin{pro}\label{prop:five_seven_dim}
	For two-state families in dimensions five, six, and seven, the optimal trace-word detection lengths satisfy
	\begin{equation}
		10\leq L_{5,2}\leq15,\quad
		12\leq L_{6,2}\leq22,\quad
		14\leq L_{7,2}\leq26.
		\label{eq:two_state_five_seven_bounds}
	\end{equation}
\end{pro}

\begin{proof}
	The lower bounds follow directly from Proposition~\ref{prop:cycle_twostate_all_d}. It remains to establish the corresponding upper bounds.
	
	\textit{Case I: $d=5$.---} The pure trace algebra of two generic $5\times5$ matrices admits a generating set consisting of trace words of length at most fifteen~\cite{suppl-Djokovic2007}. Suppose that all trace words in $\rho$ and $\sigma$ of length at most fifteen are real. Then the generating trace words take identical values on the tuples $(\rho,\sigma)$ and $(\overline\rho,\overline\sigma)$. Since every trace word is a polynomial in these generators, we obtain $\tr[w(\rho,\sigma)] =\tr[w(\overline\rho,\overline\sigma)] =\overline{\tr[w(\rho,\sigma)]}$ for every word $w$. Hence all trace words are real. By Proposition~\ref{lem:dimension-threshold}, the pair admits a common real representation. Therefore, $L_{5,2}\leq15$.
	
	\textit{Case II: $d=6$.---} By the matrix-algebra length bound for pairs of $6\times6$ matrices~\cite{suppl-Lambrou2009}, $\ell(\rho,\sigma)\leq10.$ The conjugate pair $(\overline\rho,\overline\sigma)$ has the same algebra length. Suppose that every trace word in $\rho$ and $\sigma$ of length at most twenty-two is real. Then $\tr[w(\rho,\sigma)] =\tr[w(\overline\rho,\overline\sigma)]$ for every word $w$ of length at most $2\ell+2\leq22$.
	
	By the finite unitary similarity criterion of Al'pin and Ikramov~\cite{suppl-Alpin2003}, the two pairs are simultaneously unitarily equivalent. Consequently, all trace words in $\rho$ and $\sigma$ are real. By Proposition~\ref{lem:dimension-threshold}, the pair is set-imaginarity-free. Hence $L_{6,2}\leq22$.
	
	\textit{Case III: $d=7$.---} Using the matrix-algebra length bound $\ell(\rho,\sigma)\leq12$ from Ref.~\cite{suppl-Shitov2025}, we obtain $2\ell+2\leq26$. The same argument as in Case II shows that the reality of all trace words of length at most twenty-six implies simultaneous unitary equivalence between the pair and its complex conjugate.
	
	Since the trace-word criterion is complete in dimension seven for two-state families, Proposition~\ref{lem:dimension-threshold} then guarantees a common real representation. Therefore, $L_{7,2}\leq26$.
\end{proof}

The bounds in Prop. \ref{prop:five_seven_dim} establish finite detection criteria throughout the remaining complete regimes for two-state families. However, the exact optimal detection lengths in dimensions five, six, and seven remain open.

\subsection{Finite Upper Bounds for Three-State Families}
\label{subsec:three_state_detection_bounds}

We next establish explicit finite detection bounds for three-state families in dimensions four and five. By Proposition~\ref{prop:three_state_completeness}, the trace-word criterion is complete in both dimensions. Thus it suffices to determine finite trace-word conditions that guarantee the reality of all trace-word invariants.

\begin{pro}\label{prop:ququart_three_all}
	For any three density operators $\rho_1,\rho_2,\rho_3\in\mS(4)$, the following conditions are equivalent:
	\begin{enumerate}[label=\upshape(\roman*)]
		\item The family $(\rho_1,\rho_2,\rho_3)$ is set-imaginarity-free.
		\item $\rIm\tr[w(\rho_1,\rho_2,\rho_3)]=0$ for every word $w$ of length at most ten.
	\end{enumerate}
	Moreover, the optimal detection length satisfies
	\begin{equation}
		9\leq L_{4,3}\leq10.
		\label{eq:ququart_three_bounds}
	\end{equation}
\end{pro}

\begin{proof}
	The implication (i)$\Rightarrow$(ii) follows immediately from the unitary invariance of the trace. Conversely, suppose that condition (ii) holds.
	
	The pure trace algebra of an arbitrary number of generic $4\times4$ matrices is generated by trace words of length at most ten~\cite{suppl-BenantiDrensky2008}. Therefore, the generating trace words take identical values on the tuples $(\rho_1,\rho_2,\rho_3)~  \text{and}~ (\overline{\rho_1},\overline{\rho_2}, \overline{\rho_3}).$ Since every trace word is a polynomial in these generators, we obtain $\Delta_w(\vec{\rho}) =\Delta_w(\overline{\vec{\rho}}) =\overline{\Delta_w(\vec{\rho})}$ for every word $w$. Hence all trace-word invariants of the family are real. By Proposition~\ref{prop:three_state_completeness}, the three states admit a common real representation. Thus $L_{4,3}\leq10$.
	
	To establish the lower bound, take the pair $(\rho_0,\sigma_0)$ constructed in Proposition~\ref{prop:ququart_nine} and define $\rho_1=\rho_0,~ \rho_2=\sigma_0,~ \rho_3=\frac{\rho_0+\sigma_0}{2}.$ Every trace word of length at most eight in these three states is a real linear combination of trace words of the same length in $\rho_0$ and $\sigma_0$, and is therefore real. However, Eq.~\eqref{eq:ququart_ninth_order_density} provides a nonreal trace word of length nine involving $\rho_1$ and $\rho_2$. Consequently, $L_{4,3}\geq9$, completing the proof.
\end{proof}

\begin{pro}\label{prop:ququint_three_eighteen}
	For any three density operators $\rho_1,\rho_2,\rho_3\in\mS(5)$, the following conditions are equivalent:
	\begin{enumerate}[label=\upshape(\roman*)]
		\item The family $(\rho_1,\rho_2,\rho_3)$ is set-imaginarity-free.
		\item $\rIm\tr[w(\rho_1,\rho_2,\rho_3)]=0$ for every word $w$ of length at most eighteen.
	\end{enumerate}
	Moreover, the optimal detection length satisfies
	\begin{equation}
		10\leq L_{5,3}\leq18.
		\label{eq:ququint_three_bounds}
	\end{equation}
\end{pro}

\begin{proof}
	Necessity is immediate. Conversely, suppose that all trace words in $\rho_1,\rho_2,\rho_3$ of length at most eighteen are real. By the matrix-algebra length bound in Ref.~\cite{suppl-Shitov2025}, the generated algebra has length $\ell\leq8$, and the conjugate family has the same length. Since $\tr[w(\overline{\vec\rho})]=\overline{\tr[w(\vec\rho)]}$, the assumed reality implies that the two families have identical trace words of length at most $2\ell+2\leq18$. By the finite unitary similarity criterion of Al'pin and Ikramov~\cite{suppl-Alpin2003}, they are simultaneously unitarily equivalent, so all trace words are real. Proposition~\ref{prop:three_state_completeness} then guarantees simultaneous realification, proving $L_{5,3}\leq18$. The lower bound $L_{5,3}\geq10$ follows from Proposition~\ref{prop:cycle_twostate_all_d}, completing the proof.
\end{proof}


\section{Failure of Trace-Word Completeness}
\label{sec:trace_incompleteness}


In this section, we establish the incompleteness of the trace-word criterion for general mixed-state families. Unlike the failure of a particular finite-order criterion, the counterexamples constructed below possess set imaginarity despite the reality of all their trace-word invariants. We first identify a common antiunitary obstruction and then construct explicit counterexamples at the three critical dimension-cardinality pairs $(d,n)=(4,4),(6,3)$, and $(8,2)$. These constructions subsequently extend to higher dimensions and larger families.

\subsection{Antiunitary Symmetries and Quaternionic Obstructions}
\label{subsec:quaternionic_obstruction}

As established in the preliminary results, the reality of all trace words in a family of Hermitian matrices is equivalent to the existence of a common antiunitary symmetry. However, simultaneous realification requires the existence of a common conjugation, namely, an antiunitary symmetry whose square is the identity. The following lemma provides a sufficient condition under which these two properties are inequivalent.

\begin{lemma}\label{lem:quaternionic_obstruction}
	Let $A_1,\ldots,A_n\in M_d(\mathbb C)$ be Hermitian matrices. Suppose that there exists an antiunitary operator $\Theta$ satisfying
	\begin{equation}
		\Theta A_j\Theta^{-1}=A_j, \quad\Theta^2=-I_d,
		\quad j=1,\ldots,n.
		\label{eq:quaternionic_symmetry}
	\end{equation}
	Suppose further that their common commutant is trivial, i.e.,
	\begin{equation}
		\{A_1,\ldots,A_n\}'
		:=\{X\in M_d(\mathbb C):[X,A_j]=0,\ \forall j\}
		=\mathbb CI_d.
		\label{eq:scalar_commutant}
	\end{equation}
	Then every trace word in $A_1,\ldots,A_n$ is real, whereas these matrices cannot be simultaneously made real by any common unitary transformation.
\end{lemma}

\begin{proof}
	Write $\Theta=S\mathcal K$, where $S$ is unitary and $\mathcal K$ denotes complex conjugation in the reference basis. By Eq.~\eqref{eq:quaternionic_symmetry}, we have $S\overline{A_j}S^\dagger=A_j$ for every $j$. Consequently, for every word $w$, we have $S\overline{w(A_1,\ldots,A_n)}S^\dagger=w(A_1,\ldots,A_n)$. Taking the trace and using its invariance under unitary similarity gives $\overline{\tr[w(A_1,\ldots,A_n)]}=\tr[w(A_1,\ldots,A_n)]$. Hence, every trace word in the matrices $A_1,\ldots,A_n$ is real.
	
	Suppose, to the contrary, that these matrices admit a common real representation. Then there exists a unitary $U\in U(d)$ such that $UA_jU^\dagger\in M_d(\mathbb R)$ for every $j$. It follows that the antiunitary operator $C=U^\dagger\mathcal K U$ satisfies $C^2=I_d$ and $CA_jC^{-1}=A_j$ for every $j$. Since both $C$ and $\Theta$ are antiunitary symmetries of the family, their composition $W=C\Theta^{-1}$ is unitary. Moreover, for every $j$,
	\[
	WA_jW^{-1}
	=C\Theta^{-1}A_j\Theta C^{-1}
	=CA_jC^{-1}
	=A_j.
	\]
	Thus, $W$ belongs to the common commutant. By Eq.~\eqref{eq:scalar_commutant}, we have $W=\lambda I_d$ for some $\lambda\in\mathbb C$. Since $W$ is unitary, $|\lambda|=1$, and hence $C=e^{\rmi\phi}\Theta$ for some $\phi\in\mathbb R$. However, the antilinearity of $\Theta$ implies
	\[
	C^2=(e^{\rmi\phi}\Theta)^2
	=e^{\rmi\phi}e^{-\rmi\phi}\Theta^2
	=-I_d,
	\]
	contradicting $C^2=I_d$. Therefore, no common conjugation exists, and the matrices $A_1,\ldots,A_n$ cannot be simultaneously realified.
\end{proof}

Lemma~\ref{lem:quaternionic_obstruction} identifies a quaternionic obstruction to simultaneous realification. Let $H\in\operatorname{span}_{\mathbb R}\{A_1,\ldots,A_n\}$. Since $\Theta H\Theta^{-1}=H$, if $H|v\rangle=\lambda|v\rangle$, then $H\Theta|v\rangle=\lambda\Theta|v\rangle$. Moreover, the antiunitarity of $\Theta$ and the condition $\Theta^2=-I_d$ imply
\[
\langle\Theta v|\Theta^2v\rangle
=\langle\Theta v|v\rangle
=-\langle\Theta v|v\rangle,
\]
and hence $\langle v|\Theta v\rangle=0$. Thus, every eigenvalue of $H$ is at least doubly degenerate, a phenomenon known as Kramers degeneracy. In particular, $\operatorname{span}_{\mathbb R}\{A_1,\ldots,A_n\}$ contains no matrix with a simple spectrum. This observation connects the quaternionic obstruction to the restoration of completeness under spectral nondegeneracy discussed later.

We next establish a general extension result that allows a counterexample in a fixed dimension and with a fixed number of states to generate counterexamples in higher dimensions and with larger cardinalities.

\begin{lemma}\label{lem:extension_incomplete}
	Let $A_1,\ldots,A_m\in M_{d_0}(\mathbb C)$ be pairwise distinct Hermitian matrices such that every trace word in these matrices is real, but they do not admit a common real representation. Then, for every $d\geq d_0$ and $n\geq m$, there exist $n$ distinct full-rank density operators on $\mathbb C^d$ whose trace-word invariants are all real, whereas the family is not set-imaginarity-free.
\end{lemma}

\begin{proof}
	For $d\geq d_0$, define $\widetilde A_j=A_j\oplus0_{d-d_0}$ and
	\begin{equation}
		\rho_j=\frac{I_d}{d}
		+\varepsilon\left(
		\widetilde A_j-\frac{\tr(A_j)}{d}I_d
		\right),
		\quad j=1,\ldots,m,
		\label{eq:general_density_embedding}
	\end{equation}
	where $\varepsilon>0$ is sufficiently small. Since the matrices in parentheses are traceless and Hermitian, each $\rho_j$ has unit trace and is positive definite for sufficiently small $\varepsilon$.
	
	Every nonempty word in the embedded matrices satisfies $w(\widetilde A_1,\ldots,\widetilde A_m)=w(A_1,\ldots,A_m)\oplus0_{d-d_0}$. Hence, all trace words in $\widetilde A_1,\ldots,\widetilde A_m$ are real. By expanding Eq.~\eqref{eq:general_density_embedding}, every trace word in $\rho_1,\ldots,\rho_m$ is a real linear combination of trace words in the embedded matrices and $\tr(I_d)$, and is therefore real.
	
	We now show that the embedding preserves the obstruction to simultaneous realification. Let $E=\sum_{j=1}^m A_j^2$ and $\widetilde E=E\oplus0_{d-d_0}$. Since the $A_j$ are Hermitian, we have $\langle v|E|v\rangle=\sum_{j=1}^m\|A_jv\|^2$, which implies $\ker E=\bigcap_{j=1}^m\ker A_j$. Let $\mS=(\ker E)^\perp$. Since every $A_j$ vanishes on $\ker E$ and is Hermitian, both $\ker E$ and $\mS$ are invariant under every $A_j$. Thus, $\mS$ is a common reducing subspace for all the $A_j$.
	
	Denote by $P$ the orthogonal projection onto $\mS$. Let $\lambda_1,\ldots,\lambda_s$ be the distinct nonzero eigenvalues of $E$. The real polynomial
	\[
	p(t)=1-\prod_{k=1}^s\left(1-\frac{t}{\lambda_k}\right)
	\]
	satisfies $p(0)=0$ and $p(\lambda_k)=1$ for every $k$. Consequently, by the spectral theorem, $P=p(E)$ and $\widetilde P=P\oplus0_{d-d_0}=p(\widetilde E)$.
	
	Suppose that a unitary $U\in U(d)$ simultaneously realifies $\rho_1,\ldots,\rho_m$. By Eq.~\eqref{eq:general_density_embedding}, all $U\widetilde A_jU^\dagger$ are real. Hence $Q=U\widetilde P U^\dagger=p(\sum_{j=1}^{m}(U\widetilde A_jU^\dagger)^2)$ is a real orthogonal projection. Let $V\in\mathbb R^{d\times r}$ satisfy $V^TV=I_r$ and $VV^T=Q$, where $r=r(E)$. Then $B_j=V^T(U\widetilde A_jU^\dagger)V\in M_r(\mathbb R)$. Since the original matrices vanish on their common kernel, $B_j\oplus0_{d_0-r}$ provide a common real representation of $A_1,\ldots,A_m$, a contradiction.
	
	Thus, $\rho_1,\ldots,\rho_m$ cannot be simultaneously realified. Let $\{\eta_1,\ldots,\eta_s\}$ denote their distinct members, where $2\leq s\leq m$. For any $n\geq m$, choose pairwise distinct $t_{s+1},\ldots,t_n\in(0,1)$ avoiding repetitions, and define
	\[
	\eta_j=t_j\eta_1+(1-t_j)\eta_2,
	\quad s<j\leq n.
	\]
	The resulting $n$ states are distinct and full rank. All their trace words remain real by multilinearity, whereas simultaneous realification remains impossible because the family contains the original non-realifiable subfamily.
\end{proof}

\subsection{Four or More States in Dimensions $d\geq4$}
\label{subsec:four_state_incomplete}

We first construct a counterexample consisting of four density operators on $\mathbb C^4$. The construction is based on a family of four Hermitian Clifford generators and provides the lowest-dimensional obstruction to full trace-word completeness.

\begin{pro}\label{prop:multistate_highdim_incomplete}
	For every pair of integers $d\geq4$ and $n\geq4$, there exist $n$ distinct full-rank density operators $\rho_1,\ldots,\rho_n\in\mS(d)$ such that
	\[
	\rIm\tr[w(\rho_1,\ldots,\rho_n)]=0
	~\text{for every word }w,
	\]
	whereas the family $\vec{\rho}=(\rho_1,\ldots,\rho_n)$ is not set-imaginarity-free. Consequently, the trace-word criterion is incomplete whenever $d\geq4$ and $n\geq4$.
\end{pro}

\begin{proof}
	\textit{Step 1: Clifford generators and trace-word reality.---} Let $\sigma_x,\sigma_y,\sigma_z$ denote the Pauli matrices, and define
	\begin{equation}
		\Gamma_1=\sigma_x\otimes I_2,\quad
		\Gamma_2=\sigma_z\otimes\sigma_x,\quad
		\Gamma_3=\sigma_z\otimes\sigma_z,\quad
		\Gamma_4=\sigma_y\otimes I_2.
		\label{eq:sm_clifford_generators}
	\end{equation}
	These matrices are traceless and Hermitian and satisfy
	\begin{equation}
		\Gamma_j\Gamma_k+\Gamma_k\Gamma_j=2\delta_{jk}I_4.
		\label{eq:sm_clifford_relations}
	\end{equation}
	Thus $\Gamma_j^2=I_4$, distinct generators anticommute, and $\tr(\Gamma_j\Gamma_k)=4\delta_{jk}$. Every product of the generators reduces to a signed product $W$ of distinct generators. If $W$ contains an even number of generators, choose $\Gamma_s$ appearing in $W$; otherwise, choose one not appearing in $W$. For every nonempty reduced product, Eq.~\eqref{eq:sm_clifford_relations} gives $\Gamma_sW\Gamma_s=-W$, implying $\tr(W)=0$. Hence every product reduces to $\pm I_4$ or is traceless, and
	\begin{equation}
		\tr(\Gamma_{i_1}\cdots\Gamma_{i_k})\in\{0,\pm4\}
		\label{eq:clifford_trace_values}
	\end{equation}
	for every $k\geq1$. In particular, all trace words are real.
	
	\textit{Step 2: Quaternionic obstruction.---} Define
	\begin{equation}
		S=\Gamma_1\Gamma_2\Gamma_3,\quad
		\Theta=S\mathcal K,
		\label{eq:clifford_antiunitary}
	\end{equation}
	where $\mathcal K$ denotes complex conjugation in the computational basis. Since $S$ is real and $S^2=-I_4$, we have $\Theta^2=S\overline S=-I_4$. Moreover, $S$ commutes with $\Gamma_1,\Gamma_2,\Gamma_3$ and anticommutes with $\Gamma_4$. Together with $\overline{\Gamma_j}=\Gamma_j$ for $j=1,2,3$ and $\overline{\Gamma_4}=-\Gamma_4$, this yields $\Theta\Gamma_j\Theta^{-1}=\Gamma_j$ for all $j$.
	
	To determine the common commutant, let $\Gamma_A=\prod_{j\in A}\Gamma_j$ for $A\subseteq\{1,2,3,4\}$, with $\Gamma_{\varnothing}=I_4$ and the product taken in increasing order. For $A\neq B$, the product $\Gamma_A^\dagger\Gamma_B$ reduces to a signed nonempty product of distinct generators and is therefore traceless. Since each $\Gamma_A$ is unitary, $\tr(\Gamma_A^\dagger\Gamma_B)=4\delta_{AB}$. Thus the sixteen matrices $\Gamma_A$ form an orthogonal basis of $M_4(\mathbb C)$, implying $\{\Gamma_1,\Gamma_2,\Gamma_3,\Gamma_4\}'=\mathbb CI_4$. By Lemma~\ref{lem:quaternionic_obstruction}, the generators do not admit a common real representation.
	
	\textit{Step 3: Density operators and extension.---} For $d\geq4$, define
	\begin{equation}
		\widetilde\Gamma_j=\Gamma_j\oplus0_{d-4},\quad
		\rho_j=\frac{I_d+t\widetilde\Gamma_j}{d},
		\quad j=1,\ldots,4,
		\label{eq:sm_clifford_states}
	\end{equation}
	where $0<t<1$. Since $\widetilde\Gamma_j$ has eigenvalues $\pm1$ and $0$, with $\tr\widetilde\Gamma_j=0$, the four states are full rank and pairwise distinct. By Lemma~\ref{lem:extension_incomplete}, all their trace words are real, but they do not admit a common real representation.
	
	For $n>4$, choose pairwise distinct $s_5,\ldots,s_n\in(0,1)$ and set $\rho_r=(1-s_r)\rho_1+s_r\rho_2$ for $5\leq r\leq n$. The linear independence of the generators ensures that all $n$ states are distinct. Full rank and trace-word reality are preserved by convexity and multilinearity, respectively. Since the enlarged family contains the original non-realifiable four-state family, it is not set-imaginarity-free. This completes the proof.
\end{proof}

\subsection{Three or More States in Dimensions $d\geq6$}
\label{subsec:three_state_incomplete}

We next show that the obstruction to trace-word completeness can already arise for three-state families when the Hilbert-space dimension is at least six. Unlike the preceding Clifford construction, the following counterexample is based on a block-matrix representation with a common quaternionic symmetry.

\begin{pro}\label{prop:three_state_highdim_incomplete}
	For every pair of integers $d\geq6$ and $n\geq3$, there exist $n$ distinct full-rank density operators $\rho_1,\ldots,\rho_n\in\mS(d)$ such that
	\[
	\rIm\tr[w(\rho_1,\ldots,\rho_n)]=0
	~\text{for every word }w,
	\]
	whereas the family $\vec{\rho}=(\rho_1,\ldots,\rho_n)$ is not set-imaginarity-free. Consequently, the trace-word criterion is incomplete whenever $d\geq6$ and $n\geq3$.
\end{pro}

\begin{proof}
	Let $\sigma_x$ and $\sigma_z$ denote the Pauli matrices, and define the following Hermitian matrices in $M_6(\mathbb C)$:
	\begin{equation}
		H=\operatorname{diag}(-I_2,0_2,I_2),
		\label{eq:three_state_H}
	\end{equation}
	and
	\begin{equation}
		B=
		\begin{pmatrix}
			0&I_2&0\\
			I_2&0&I_2\\
			0&I_2&0
		\end{pmatrix},
		\quad
		C=
		\begin{pmatrix}
			0&Q_1&0\\
			Q_1^\dagger&0&Q_2\\
			0&Q_2^\dagger&0
		\end{pmatrix},
		\label{eq:three_state_BC}
	\end{equation}
	where $Q_1=\rmi\sigma_z$ and $Q_2=\rmi\sigma_x$.
	
	\textit{Step 1: Common quaternionic symmetry.---} Let $J=\left(\begin{smallmatrix}0&1\\-1&0\end{smallmatrix}\right)$, $S=I_3\otimes J$, and $\Theta=S\mathcal K$. Since $J$ is real and $J^2=-I_2$,
	\begin{equation}
		\Theta^2=S\overline S=-I_6.
		\label{eq:three_state_theta_square}
	\end{equation}
	The block structures of $H$ and $B$ give $\Theta H\Theta^{-1}=H$ and $\Theta B\Theta^{-1}=B$. Moreover, $J\sigma_zJ^\dagger=-\sigma_z$ and $J\sigma_xJ^\dagger=-\sigma_x$ imply $J\overline{Q_k}J^\dagger=Q_k$ for $k=1,2$, and hence $\Theta C\Theta^{-1}=C$. Thus $\Theta$ is a common antiunitary symmetry of $H,B,C$ satisfying $\Theta^2=-I_6$.
	
	\textit{Step 2: Scalar common commutant.---} Let $X\in M_6(\mathbb C)$ commute with $H,B,C$. Since $H$ has three distinct eigenvalues, $[X,H]=0$ implies $X=\operatorname{diag}(M_1,M_2,M_3)$, where $M_j\in M_2(\mathbb C)$. The relation $[X,B]=0$ gives $M_1=M_2=M_3=M$, while $[X,C]=0$ yields $[M,Q_1]=[M,Q_2]=0$, equivalently $[M,\sigma_z]=[M,\sigma_x]=0$. These conditions force $M=\alpha I_2$ for some $\alpha\in\mathbb C$. Therefore,
	\begin{equation}
		\{H,B,C\}'=\mathbb CI_6.
		\label{eq:three_state_commutant}
	\end{equation}
	By Lemma~\ref{lem:quaternionic_obstruction}, all trace words in $H,B,C$ are real, although these matrices do not admit a common real representation.
	
	\textit{Step 3: Density operators and extension.---} For $d\geq6$, set $\widetilde H=H\oplus0_{d-6}$, $\widetilde B=B\oplus0_{d-6}$, and $\widetilde C=C\oplus0_{d-6}$, and define
	\begin{equation}
		\rho_1=\frac{I_d+\widetilde H/4}{d},~
		\rho_2=\frac{I_d+\widetilde B/4}{d},~
		\rho_3=\frac{I_d+\widetilde C/4}{d}.
		\label{eq:three_state_density_operators}
	\end{equation}
	Since $\tr H=\tr B=\tr C=0$ and $\|H\|=1$, $\|B\|=\|C\|=\sqrt2<4$, these are distinct full-rank density operators. By Lemma~\ref{lem:extension_incomplete}, all their trace words are real, but they do not admit a common real representation.
	
	For $n>3$, choose pairwise distinct $s_4,\ldots,s_n\in(0,1)$ and set $\rho_r=(1-s_r)\rho_1+s_r\rho_2$ for $4\leq r\leq n$. Since $H,B,C$ are linearly independent over $\mathbb R$, all $n$ states are distinct. They remain full rank, and multilinearity preserves the reality of all trace words. The enlarged family is not set-imaginarity-free, since it contains the original non-realifiable triple. This completes the proof.
\end{proof}

\subsection{Two or More States in Dimensions $d\geq8$}
\label{subsec:two_state_incomplete}

We finally consider two-state families. As established in the preliminary results, the reality of all trace words in two Hermitian matrices $A$ and $B$ is equivalent to the matrix $T=A+\rmi B$ being unitarily equivalent to its transpose (UET), whereas simultaneous realification of $A$ and $B$ is equivalent to $T$ being unitarily equivalent to a complex symmetric matrix (UECSM). The distinction between these two matrix-theoretic properties provides a construction of two-state counterexamples in dimensions $d\geq8$.

\begin{pro}\label{prop:high_dimensional_bargmann}
	For every pair of integers $d\geq8$ and $n\geq2$, there exist $n$ distinct full-rank density operators $\rho_1,\ldots,\rho_n\in\mS(d)$ such that
	\[
	\rIm\tr[w(\rho_1,\ldots,\rho_n)]=0
	~\text{for every word }w,
	\]
	whereas the family $\vec{\rho}=(\rho_1,\ldots,\rho_n)$ is not set-imaginarity-free. Consequently, the trace-word criterion is incomplete whenever $d\geq8$ and $n\geq2$.
\end{pro}

\begin{proof}
	Consider the real matrices
	\begin{equation}
		D=\operatorname{diag}(1,2,3,4),\quad
		K=
		\begin{pmatrix}
			0&1&1&1\\
			-1&0&1&1\\
			-1&-1&0&1\\
			-1&-1&-1&0
		\end{pmatrix}.
		\label{eq:garcia_tener_matrices}
	\end{equation}
	Define $M_8=\left(\begin{smallmatrix}D&K\\0&D\end{smallmatrix}\right)$. Since $D^T=D$ and $K^T=-K$, the unitary matrix $\Omega=\left(\begin{smallmatrix}0&I_4\\-I_4&0\end{smallmatrix}\right)$ satisfies $\Omega M_8^T\Omega^\dagger=M_8$. Thus $M_8$ is UET, whereas the skew-Hamiltonian construction of Garcia and Tener~\cite{suppl-GarciaTener2012} shows that it is not UECSM.
	
	Write $M_8=H_1+\rmi H_2$, where
	\begin{equation}
		H_1=
		\begin{pmatrix}
			D&K/2\\
			-K/2&D
		\end{pmatrix},\quad
		H_2=
		\begin{pmatrix}
			0&K/(2\rmi)\\
			K/(2\rmi)&0
		\end{pmatrix}.
		\label{eq:M8_H1}
	\end{equation}
	Here $H_1=(M_8+M_8^\dagger)/2$ and $H_2=(M_8-M_8^\dagger)/(2\rmi)$ are Hermitian. By Lemmas~\ref{uet} and \ref{lem:UECSM}, all trace words in $(H_1,H_2)$ are real, but the pair does not admit a common real representation.
	
	For every $d\geq8$, let $H_{1,d}=H_1\oplus0_{d-8}$, $H_{2,d}=H_2\oplus0_{d-8}$, and $\varepsilon_d=1/(100d)$. Define
	\begin{equation}
		\rho_d=\frac{I_d}{d}
		+\varepsilon_d\left(H_{1,d}-\frac{20}{d}I_d\right),\quad
		\sigma_d=\frac{I_d}{d}+\varepsilon_d H_{2,d}.
		\label{eq:rho_d_counterexample}
	\end{equation}
	Since $\tr H_1=20$, $\tr H_2=0$, $\|H_{1,d}-20I_d/d\|_2^2=66-400/d<100^2$, and $\|H_{2,d}\|_2^2=6<100^2$, both states have unit trace and are positive definite. They are distinct, and Lemma~\ref{lem:extension_incomplete} implies $\rIm\tr[w(\rho_d,\sigma_d)]=0$ for every word $w$, whereas $(\rho_d,\sigma_d)$ is not set-imaginarity-free.
	
	For $n>2$, choose pairwise distinct $s_3,\ldots,s_n\in(0,1)$ and set $\rho_1=\rho_d$, $\rho_2=\sigma_d$, and $\rho_r=(1-s_r)\rho_d+s_r\sigma_d$ for $3\leq r\leq n$. All $n$ states are distinct and full rank. Multilinearity preserves trace-word reality, while the original non-realifiable pair prevents a common real representation of the enlarged family. This completes the proof.
\end{proof}

\section{Spectral nondegeneracy restores completeness}
\label{sec:nondegeneracy}

As shown in the preceding sections, the reality of all trace-word
invariants does not, in general, guarantee the existence of a common
real representation. In this section, we show that completeness can
be restored whenever the real linear span of the states contains a
Hermitian matrix with a nondegenerate spectrum. We first establish
that this condition holds generically, then derive a finite trace-word
criterion in arbitrary dimensions and prove that, for $d\geq 3$,
the optimal detection length is independent of the cardinality of
the state family.

\subsection{Genericity of the spectral nondegeneracy condition}
\label{subsec:genericity}

For fixed $d\geq 2$ and $n\geq 2$, let $H(t)=\sum_{r=1}^{n}t_r\rho_r$ and define
\begin{equation}
	\mathcal G_{d,n}
	=
	\left\{
	\vec{\rho}\in\mathcal S(d)^n:
	\begin{array}{l}
		\text{there exists }t\in\mathbb R^n\text{ such that}\\
		H(t)\text{ has a nondegenerate spectrum}
	\end{array}
	\right\}.
\end{equation}
For $d\geq 3$, this condition can be satisfied even when every individual state has a degenerate spectrum.

\begin{pro}
	For every $d\geq 2$ and $n\geq 2$, the set $\mathcal G_{d,n}$ is open, dense, and of full measure in $\mathcal S(d)^n$, with respect to the relative topology and the Lebesgue measure induced by its affine hull. Moreover, for every $\vec{\rho}\in\mathcal G_{d,n}$, the set of $t\in\mathbb R^n$ for which $H(t)$ has a nondegenerate spectrum is open, dense, and of full Lebesgue measure in $\mathbb R^n$.
\end{pro}

\begin{proof}
	Let
	\begin{equation}
		D(A)=\prod_{i<j}
		\bigl(\lambda_i(A)-\lambda_j(A)\bigr)^2
	\end{equation}
	denote the discriminant of the characteristic polynomial of a Hermitian matrix $A$.
	As a symmetric polynomial in the eigenvalues of $A$, $D(A)$ is a polynomial in the independent real coordinates of $A$, and $D(A)\neq 0$ if and only if $A$ has a nondegenerate spectrum.
	
	The openness of $\mathcal G_{d,n}$ follows from the continuity of $D$, since any fixed linear combination with a nondegenerate spectrum retains this property
	under sufficiently small perturbations of the states.
	
	To establish density and full measure, observe that $\mathcal G_{d,n}$ contains every family for which $\rho_1$ has a nondegenerate spectrum. Let $\mathcal A_d$ denote the affine space of trace-one Hermitian matrices. The polynomial  $P(\vec{\rho})=D(\rho_1)$ is not identically zero on $\mathcal A_d^n$, as witnessed by $\rho_1=\frac{2}{d(d+1)} \operatorname{diag}(1,2,\ldots,d)$.
	Hence its zero set has empty interior and Lebesgue measure zero in $\mathcal A_d^n$. Since $\mathcal S(d)^n$ is a convex set with nonempty interior in $\mathcal A_d^n$ and $\mathcal S(d)^n\setminus\mathcal G_{d,n}$ is contained in this zero set, $\mathcal G_{d,n}$ is dense and of full measure in $\mathcal S(d)^n$.
	
	Finally, fix $\vec{\rho}\in\mathcal G_{d,n}$ and consider the polynomial $F(t)=D(H(t))$. By definition, there exists $t_0\in\mathbb R^n$ such that $F(t_0)\neq 0$. Thus $F$ is not identically zero, and its zero set is closed, has empty interior, and has Lebesgue measure zero in $\mathbb R^n$. The second assertion follows.
\end{proof}

\subsection{Cycle Characterization under Spectral Nondegeneracy}
\label{subsec:cycle_characterization_nondegenerate}

We first explain why spectral nondegeneracy eliminates the obstruction associated with common antiunitary symmetries. Suppose that all trace-word invariants of $\vec{\rho}$ are real. By Lemma~\ref{lem:trace-reality-unitary-equivalence}, there exists a common antiunitary symmetry $\Theta$ satisfying $\Theta\rho_r\Theta^{-1}=\rho_r, ~ r=1,\ldots,n.$ Since $H$ is a real linear combination of the $\rho_r$, we also have $\Theta H\Theta^{-1}=H$. Let $\{|j\rangle\}_{j=1}^d$ be an orthonormal eigenbasis of $H$, with $H|j\rangle=h_j|j\rangle$. The nondegeneracy of the spectrum implies that each eigenspace of $H$ is one-dimensional. Consequently, $\Theta|j\rangle=e^{\rmi\phi_j}|j\rangle$ for some $\phi_j\in\mathbb R$. By the antilinearity of $\Theta$, $\Theta^2|j\rangle =e^{-\rmi\phi_j}\Theta|j\rangle =|j\rangle.$ Therefore, $\Theta^2=I_d$, and $\Theta$ is a common conjugation of the state family. By Lemma~\ref{lem:realification-conjugation}, the family is set-imaginarity-free.

This argument establishes completeness under spectral nondegeneracy when trace words of arbitrary length are considered. To obtain an explicit finite-order criterion, we next characterize simultaneous realification through cycle phases in the eigenbasis of $H$, paralleling the Gram-graph criterion for pure-state families.

\begin{lemma}\label{lem:cycle_realification}
	Let $\vec{\rho}=(\rho_1,\ldots,\rho_n)\in\mathcal G_{d,n}$, and let $H$ be a real linear combination of the $\rho_r$ with a nondegenerate spectrum. In a fixed orthonormal eigenbasis of $H$, write $x_{ab}^{(r)}=(\rho_r)_{ab}$ for $a\neq b$.   Then $\vec{\rho}$ is set-imaginarity-free if and only if
	\begin{equation}
		\rIm\left(
		\prod_{a=1}^{k}x_{i_ai_{a+1}}^{(r_a)}
		\right)=0
		\label{eq:general_cycle_condition}
	\end{equation}
	for every $2\leq k\leq d$, all pairwise distinct indices $i_1,\ldots,i_k$, and all state labels $r_1,\ldots,r_k$, where $i_{k+1}=i_1$.
\end{lemma}

\begin{proof}
	Suppose first that $\vec{\rho}$ is set-imaginarity-free. Then there exists a unitary matrix $U$ such that $U\rho_rU^\dagger$ is real symmetric for every $r$. Since $H$ is a real linear combination of the $\rho_r$, the matrix $UHU^\dagger$ is also real symmetric.
	
	In the fixed eigenbasis of $H$, we have $H=\operatorname{diag}(h_1,\ldots,h_d), ~ h_i\neq h_j\quad(i\neq j).$ By the spectral theorem for real symmetric matrices, there exists a real orthogonal matrix $O$ such that $OUHU^\dagger O^T=H.$ Hence the unitary matrix $OU$ commutes with $H$. Since $H$ has a nondegenerate spectrum, $OU$ must be diagonal in the fixed eigenbasis of $H$. Thus there exists a diagonal unitary matrix $D=\operatorname{diag} (e^{\rmi\phi_1},\ldots,e^{\rmi\phi_d})$ such that $D\rho_rD^\dagger$ is real symmetric for every $r$.
	
	Under diagonal-unitary conjugation, the matrix entries transform according to
	\begin{equation}
		(D\rho_rD^\dagger)_{ij}
		=e^{\rmi(\phi_i-\phi_j)}x_{ij}^{(r)}.
		\label{eq:multistate_diagonal_phase}
	\end{equation}
	Moreover, every cycle product is invariant under this transformation, since $\prod_{a=1}^{k} e^{\rmi(\phi_{i_a}-\phi_{i_{a+1}})} =1.$ Therefore, $\prod_{a=1}^{k} (D\rho_{r_a}D^\dagger)_{i_ai_{a+1}} = \prod_{a=1}^{k} x_{i_ai_{a+1}}^{(r_a)}.$ Since all entries of the transformed density operators are real, every cycle product in Eq.~\eqref{eq:general_cycle_condition} is real.
	
	Conversely, suppose that Eq.~\eqref{eq:general_cycle_condition} holds. Consider the support multigraph $G$ with vertex set $\{1,\ldots,d\}$, where each nonzero matrix entry $x_{ij}^{(r)}$ with $i<j$ defines an edge labelled by $r$ between vertices $i$ and $j$. Parallel edges are allowed when the same pair of indices corresponds to nonzero entries of different density operators. The weight associated with the oriented edge from $i$ to $j$ is $x_{ij}^{(r)}$, and reversing the orientation conjugates its weight.
	
	By assumption, the weight product along every simple cycle of $G$ is real, including cycles of length two formed by parallel edges. Choose a spanning forest $F$ of the underlying graph, selecting one labelled edge for each forest edge. We construct a diagonal unitary matrix $D$ such that the weight of every selected edge becomes positive real.
	
	To this end, choose one root in each connected component and assign its phase to be zero. For each selected edge from an assigned vertex $i$ to an unassigned vertex $j$, with state label $r$, recursively define $\phi_j=\phi_i+\arg x_{ij}^{(r)}.$ Since the spanning forest contains no cycles, these phase assignments are consistent. Equation~\eqref{eq:multistate_diagonal_phase} then gives $(D\rho_rD^\dagger)_{ij} =|x_{ij}^{(r)}|$ for every selected edge.
	
	Now consider an arbitrary edge $e=(i,j,r)$ not selected in the spanning forest. Let $P_{j\to i}$ denote the unique forest path from $j$ to $i$. The edge $e$ together with this path forms a fundamental cycle, whose length is at most $d$. If $e$ is parallel to a selected forest edge, the corresponding fundamental cycle has length two.
	
	By the reality and diagonal-unitary invariance of the corresponding cycle product, we obtain
	\[
	0
	=
	\rIm\left[
	(D\rho_rD^\dagger)_{ij}
	\prod_{(a,b,s)\in P_{j\to i}}
	(D\rho_sD^\dagger)_{ab}
	\right]
	=
	\left(
	\prod_{(a,b,s)\in P_{j\to i}}
	|x_{ab}^{(s)}|
	\right)
	\rIm(D\rho_rD^\dagger)_{ij}.
	\]
	Since every selected forest edge has a nonzero weight, the product of their moduli is strictly positive. Consequently, $\rIm(D\rho_rD^\dagger)_{ij}=0.$ Thus every nonzero off-diagonal entry of every transformed density operator is real. Together with the reality of the diagonal entries, this implies that $D\rho_rD^\dagger$ is real symmetric for every $r$. Hence $\vec{\rho}$ is set-imaginarity-free.
\end{proof}

\subsection{A Universal Finite Detection Criterion}
\label{subsec:nondegenerate_finite_criterion}

The cycle characterization established in Lemma~\ref{lem:cycle_realification} provides a geometric criterion for simultaneous realification. We now show that all the required cycle conditions can be recovered from trace-word invariants of bounded length by using the spectral projectors of a nondegenerate Hermitian matrix in the real linear span of the state family.

\addtocounter{theorem}{-1}
\begin{theorem}\label{thm:simple_spectrum_finite_criterion}
	Let $\vec{\rho}=(\rho_1,\ldots,\rho_n)\in\mathcal G_{d,n}$. Then the following conditions are equivalent:
	\begin{enumerate}[label=\upshape(\roman*)]
		\item The family $\vec{\rho}$ is set-imaginarity-free.
		\item For every word $w$ of length at most $d^2$,
		\begin{equation}
			\rIm\Delta_w(\vec{\rho})=0.
			\label{eq:nondegenerate_finite_trace_condition}
		\end{equation}
	\end{enumerate}
	Consequently, for every $d\geq2$ and $n\geq2$,
	\begin{equation}
		L_{d,n}^{\mathrm{nd}}\leq d^2.
		\label{eq:nondegenerate_universal_upper_bound}
	\end{equation}
\end{theorem}

\begin{proof}
	The implication (i)$\Rightarrow$(ii) follows immediately from the unitary invariance of the trace.
	
	Conversely, suppose that condition (ii) holds. By assumption, there exists a Hermitian matrix $H=\sum_{r=1}^{n}t_r\rho_r, ~ t_r\in\mathbb R,$ with a nondegenerate spectrum. In an orthonormal eigenbasis of $H$, write $H=\operatorname{diag}(h_1,\ldots,h_d), ~ h_i\neq h_j\quad(i\neq j).$ For each $i\in\{1,\ldots,d\}$, define the spectral projector
	\begin{equation}
		P_i=
		\prod_{j\neq i}
		\frac{H-h_jI_d}{h_i-h_j}
		=|i\rangle\langle i|.
		\label{eq:lagrange_spectral_projector}
	\end{equation}
	Since the eigenvalues $h_1,\ldots,h_d$ are real and pairwise distinct, each $P_i$ is a real polynomial in $H$ of degree at most $d-1$. In particular, there exist real coefficients $c_{ia}$ such that $P_i=\sum_{a=0}^{d-1}c_{ia}H^a.$
	
	For any $2\leq k\leq d$, pairwise distinct indices $i_1,\ldots,i_k$, and state labels $r_1,\ldots,r_k$, we have
	\begin{equation}
		\tr(P_{i_1}\rho_{r_1}
		P_{i_2}\rho_{r_2}\cdots
		P_{i_k}\rho_{r_k})
		=
		\prod_{a=1}^{k}
		\langle i_a|\rho_{r_a}|i_{a+1}\rangle
		=
		\prod_{a=1}^{k}
		(\rho_{r_a})_{i_ai_{a+1}},
		\label{eq:spectral_projector_cycle_identity}
	\end{equation}
	where $i_{k+1}=i_1$.
	
	Substituting the polynomial expressions for the spectral projectors into the left-hand side of Eq.~\eqref{eq:spectral_projector_cycle_identity} gives
	\[
	\tr(P_{i_1}\rho_{r_1}\cdots
	P_{i_k}\rho_{r_k})
	=
	\sum_{a_1,\ldots,a_k=0}^{d-1}
	\left(\prod_{j=1}^{k}c_{i_ja_j}\right)
	\tr(H^{a_1}\rho_{r_1}\cdots
	H^{a_k}\rho_{r_k}).
	\]
	Every term in this expansion contains at most $a_1+\cdots+a_k+k \leq k(d-1)+k=kd$ factors of $H$ and the density operators. Since $H$ is a real linear combination of the $\rho_r$, each such term is itself a real linear combination of trace words in $\rho_1,\ldots,\rho_n$ of length at most $kd$.
	
	For $2\leq k\leq d$, we have $kd\leq d^2$. Therefore, condition (ii) implies that $\rIm\tr(P_{i_1}\rho_{r_1} \cdots P_{i_k}\rho_{r_k})=0.$ By Eq.~\eqref{eq:spectral_projector_cycle_identity}, this is equivalent to $\rIm\left( \prod_{a=1}^{k} (\rho_{r_a})_{i_ai_{a+1}} \right)=0.$ Thus all the cycle conditions in Lemma~\ref{lem:cycle_realification} are satisfied, and consequently $\vec{\rho}$ admits a common real representation.
	
	This establishes the equivalence between conditions (i) and (ii), and hence $L_{d,n}^{\mathrm{nd}}\leq d^2$.
\end{proof}

Theorem~\ref{thm:simple_spectrum_finite_criterion} establishes a finite detection criterion in arbitrary dimensions, independently of the cardinality of the state family. The bound $d^2$ arises from the combination of two dimension-dependent quantities: the maximal length $d$ of a simple cycle in the support multigraph and the maximal polynomial degree $d-1$ required to express a rank-one spectral projector in terms of $H$.

Importantly, the theorem applies even in the dimension-cardinality regimes where the unrestricted trace-word criterion is incomplete. Spectral nondegeneracy therefore removes not only the obstruction to completeness but also the possibility that arbitrarily high trace-word orders are required.

\subsection{Reduction to Two-State Families}
\label{subsec:nondegenerate_two_state_reduction}

Although Theorem~\ref{thm:simple_spectrum_finite_criterion} provides a universal upper bound on the detection length, it does not determine whether the optimal detection length depends on the number of states in the family. We now establish a stronger result: under spectral nondegeneracy, the optimal detection length for an arbitrary multistate family is exactly the same as that for a two-state family in the same dimension, provided that $d\geq3$.

\begin{theorem}\label{thm:nondegenerate_reduction}
	Let $d\geq3$ and $n\geq2$. Denote by $L_{d,n}^{\mathrm{nd}}$ the optimal uniform trace-word detection length for families in $\mathcal G_{d,n}$. Then
	\begin{equation}
		L_{d,n}^{\mathrm{nd}}
		=L_{d,2}^{\mathrm{nd}}.
		\label{eq:nondegenerate_two_state_reduction}
	\end{equation}
\end{theorem}

\begin{proof}
	Let $d\geq3$ and set $M=\max\{L_{d,2}^{\mathrm{nd}},2d-1\}$. Suppose that all trace words in $\rho_1,\ldots,\rho_n$ of length at most $M$ are real. By assumption, their real linear span contains a Hermitian matrix $H$ with a nondegenerate spectrum. In an eigenbasis of $H$, write $H=\operatorname{diag}(h_1,\ldots,h_d)$, with pairwise distinct $h_i$, and $\rho_r=(b_{ij}^{(r)})$. Choose a real linear combination $K=\sum_{r=1}^n t_r\rho_r=(k_{ij})$ such that $k_{ij}\neq0$ whenever $b_{ij}^{(r)}\neq0$ for some $r$. Such a choice exists because each forbidden equation $\sum_r t_rb_{ij}^{(r)}=0$ defines a proper real linear subspace of $\mathbb R^n$, and finitely many such subspaces cannot cover $\mathbb R^n$.
	
	Since $H$ and $K$ belong to the real span of the states, all their trace words of length at most $M$ are real. To apply the two-state criterion, replace them by $\widetilde H=I_d/d+\varepsilon(H-\tr(H)I_d/d)$ and $\widetilde K=I_d/d+\varepsilon(K-\tr(K)I_d/d)$, where $\varepsilon>0$ is sufficiently small. These are full-rank density operators, and $\widetilde H$ has a nondegenerate spectrum. Their trace words of length at most $M$ remain real, so the definition of $L_{d,2}^{\mathrm{nd}}$ guarantees that $\widetilde H$ and $\widetilde K$, and hence $H$ and $K$, can be simultaneously realified. Since $H$ has distinct eigenvalues, a further real orthogonal transformation yields a diagonal unitary $D$ satisfying $DHD^\dagger=H$ and $DKD^\dagger\in M_d(\mathbb R)$.
	
	We show that the same $D$ realifies every $\rho_r$. For each $r$ and $i<j$, put $c_{ij}^{(r)}=\rIm(b_{ij}^{(r)}\overline{k_{ij}})$. Since $a+b+2\leq2d-1\leq M$ whenever $0\leq a<b\leq d-1$, expansion in the eigenbasis of $H$ gives
	\begin{equation}
		0=\rIm\tr(H^a\rho_rH^bK)
		=\sum_{i<j}(h_i^ah_j^b-h_j^ah_i^b)c_{ij}^{(r)}.
		\label{eq:relative_phase_linear_system}
	\end{equation}
	For each $r$, these equations form a homogeneous system with coefficient matrix $C_2(V)$, the second compound matrix of the Vandermonde matrix $V=(h_j^a)_{0\leq a\leq d-1,\,1\leq j\leq d}$. Since the $h_i$ are distinct, $\det C_2(V)=(\det V)^{d-1}\neq0$, so $c_{ij}^{(r)}=0$ for all $i<j$ and $r$. Whenever $k_{ij}\neq0$, this implies $b_{ij}^{(r)}/k_{ij}\in\mathbb R$. If $k_{ij}=0$, the choice of $K$ ensures that $b_{ij}^{(r)}=0$ for every $r$. Since $DKD^\dagger$ is real and $D$ is diagonal, every off-diagonal entry of $D\rho_rD^\dagger$ is real; its diagonal entries are real by Hermiticity. Thus all the states are simultaneously realified, establishing $L_{d,n}^{\mathrm{nd}}\leq M$. By Proposition~\ref{prop:cycle_twostate_all_d}, we have $L_{d,2}^{\mathrm{nd}}\geq2d$, so $M=L_{d,2}^{\mathrm{nd}}$ and hence $L_{d,n}^{\mathrm{nd}}\leq L_{d,2}^{\mathrm{nd}}$.
	
	For the reverse inequality, let $(\rho_0,\sigma_0)$ be a two-state family witnessing the optimality of $L_{d,2}^{\mathrm{nd}}$. For $n>2$, adjoin distinct states $\rho_r=(1-s_r)\rho_0+s_r\sigma_0$, where $s_r\in(0,1)$ are pairwise distinct. The enlarged family has the same real linear span and therefore preserves the spectral nondegeneracy assumption. Every trace word below order $L_{d,2}^{\mathrm{nd}}$ remains real, while the family cannot be simultaneously realified because it contains the original pair. Hence $L_{d,n}^{\mathrm{nd}}\geq L_{d,2}^{\mathrm{nd}}$, proving $L_{d,n}^{\mathrm{nd}}=L_{d,2}^{\mathrm{nd}}$.
\end{proof}

Theorem~\ref{thm:nondegenerate_reduction} establishes that, under spectral nondegeneracy, increasing the cardinality of a state family does not increase its optimal uniform trace-word detection length. The reduction relies on two complementary ingredients: a representative pair $(H,K)$ that determines a candidate common real basis, and relative phase constraints of order at most $2d-1$ that guarantee the compatibility of every remaining state with this basis.

We emphasize that the representative matrices $H$ and $K$ are constructed as real linear combinations of the original density operators. The theorem therefore does not assert that simultaneous realification of an arbitrary pair of states selected from the original family is sufficient for simultaneous realification of the entire family. Rather, it establishes an exact reduction of the optimal uniform detection-length problem to the corresponding two-state problem.



\begin{thebibliography}{99}

\bibitem{Pancharatnam1956} S. Pancharatnam,
Generalized theory of interference, and its applications. Part I. Coherent pencils,
Proc. Indian Acad. Sci. A \textbf{44}, 247--262 (1956).

\bibitem{Berry1984} M. V. Berry,
Quantal phase factors accompanying adiabatic changes,
Proc. R. Soc. Lond. A \textbf{392}, 45--57 (1984).

\bibitem{MukundaSimon1993} N. Mukunda and R. Simon,
Quantum kinematic approach to the geometric phase. I. General formalism,
Ann. Phys. \textbf{228}, 205--268 (1993).

\bibitem{HickeyGour2018} A. Hickey and G. Gour,
Quantifying the imaginarity of quantum mechanics,
J. Phys. A: Math. Theor. \textbf{51}, 414009 (2018).

\bibitem{Wu2021} K.-D. Wu \emph{et al.},
Operational resource theory of imaginarity,
Phys. Rev. Lett. \textbf{126}, 090401 (2021).

\bibitem{Ye2026Shor} L. Ye, C. Wu, Z. Wu, and S.-M. Fei,
Imaginarity as a resource in Shor's algorithm,
Phys. Rev. A (in press, 2026), doi:10.1103/tbfx-9ptz.

\bibitem{Ji2018} Z. Ji, Y.-K. Liu, and F. Song,
Pseudorandom quantum states,
in \emph{Advances in Cryptology CRYPTO 2018} (Springer International, Cham, 2018), p. 126.

\bibitem{Kretschmer2021} W. Kretschmer,
Quantum pseudorandomness and classical complexity,
in \emph{16th Conference on the Theory of Quantum Computation, Communication and Cryptography (TQC2021)} (Schloss Dagstuhl Leibniz-Zentrum f\"{u}r Informatik, Wadern, 2021).

\bibitem{Bansal2025prx} N. Bansal, W.-K. Mok, K. Bharti, D. E. Koh, and T. Haug,
Pseudorandom density matrices,
PRX Quantum \textbf{6}, 020322 (2025).

\bibitem{Barnum1996} H. Barnum, C. M. Caves, C. A. Fuchs, R. Jozsa, and B. Schumacher,
Noncommuting mixed states cannot be broadcast,
Phys. Rev. Lett. \textbf{76}, 2818 (1996).

\bibitem{Piani2008prl} M. Piani, P. Horodecki, and R. Horodecki,
No-local-broadcasting theorem for multipartite quantum correlations,
Phys. Rev. Lett. \textbf{100}, 090502 (2008).

\bibitem{Lostaglio2019prl} M. Lostaglio and M. P. M\"{u}ller,
Coherence and asymmetry cannot be broadcast,
Phys. Rev. Lett. \textbf{123}, 020403 (2019).

\bibitem{Marvian2019prl} I. Marvian and R. W. Spekkens,
No-broadcasting theorem for quantum asymmetry and coherence and a trade-off relation for approximate broadcasting,
Phys. Rev. Lett. \textbf{123}, 020404 (2019).

\bibitem{Rivas2014rpp} A. Rivas, S. F. Huelga, and M. B. Plenio,
Quantum non-Markovianity: Characterization, quantification and detection,
Rep. Prog. Phys. \textbf{77}, 094001 (2014).

\bibitem{Shchesnovich2015pra} V. S. Shchesnovich,
Partial indistinguishability theory for multiphoton experiments in multiport devices,
Phys. Rev. A \textbf{91}, 013844 (2015).

\bibitem{Shchesnovich2018pra} V. S. Shchesnovich and M. E. O. Bezerra,
Collective phases of identical particles interfering on linear multiports,
Phys. Rev. A \textbf{98}, 033805 (2018).

\bibitem{Jones2020} A. E. Jones, A. J. Menssen, H. M. Chrzanowski, T. A. W. Wolterink, V. S. Shchesnovich, and I. A. Walmsley,
Multiparticle interference of pairwise distinguishable photons,
Phys. Rev. Lett. \textbf{125}, 123603 (2020).

\bibitem{Jones2023pra} A. E. Jones, S. Kumar, S. D'Aurelio, M. Bayerbach, A. J. Menssen, and S. Barz,
Distinguishability and mixedness in quantum interference,
Phys. Rev. A \textbf{108}, 053701 (2023).

\bibitem{Designolle2021prl} S. Designolle, R. Uola, K. Luoma, and N. Brunner,
Set coherence: Basis-independent quantification of quantum coherence,
Phys. Rev. Lett. \textbf{126}, 220404 (2021).

\bibitem{MiyazakiMatsumoto2022} J. Miyazaki and K. Matsumoto,
Imaginarity-free quantum multiparameter estimation,
Quantum \textbf{6}, 665 (2022).

\bibitem{PanGuoWang2026scm} J. Pan, Y. Guo, and Y. Wang,
Measure of set coherence,
arXiv:2610.34784 (2026).

\bibitem{Guo2026pra} Y. Guo, J. Pan, Y. Wang, and S. Du,
Measure of set imaginarity,
Phys. Rev. A \textbf{114}, 022453 (2026).

\bibitem{ChienWaldron2016} T. Y. Chien and S. Waldron,
A characterization of projective unitary equivalence of finite frames and applications,
SIAM J. Discrete Math. \textbf{30}, 976--994 (2016).

\bibitem{Oszmaniec2024} M. Oszmaniec, D. J. Brod, and E. F. Galv\~ao,
Measuring relational information between quantum states, and applications,
New J. Phys. \textbf{26}, 013053 (2024).

\bibitem{Fernandes2024} C. Fernandes, R. Wagner, L. Novo, and E. F. Galv\~ao,
Unitary-invariant witnesses of quantum imaginarity,
Phys. Rev. Lett. \textbf{133}, 190201 (2024).

\bibitem{LiTan2025} M.-S. Li and Y.-X. Tan,
Bargmann invariants for quantum imaginarity,
Phys. Rev. A \textbf{111}, 022409 (2025).

\bibitem{LiWagnerZhang2026} M.-S. Li, R. Wagner, and L. Zhang,
Multistate imaginarity and coherence in qubit systems,
Phys. Rev. A \textbf{113}, 012428 (2026).

\bibitem{SimonovWagner2025} K. Simonov, R. Wagner, and E. F. Galv{\~a}o,
Estimation of multivariate traces of states given partial classical information,
Phys. Rev. A \textbf{112}, 062435 (2025).

\bibitem{ZhangXieLi2025} L. Zhang, B. Xie, and B. Li,
Geometry of sets of Bargmann invariants,
Phys. Rev. A \textbf{111}, 042417 (2025).

\bibitem{Xu2025} J. Xu,
Numerical ranges of Bargmann invariants,
arXiv:2506.13266 (2025).

\bibitem{ZhangXieTao2025} L. Zhang, B. Xie, and Y. Tao,
Bargmann-invariant framework for local unitary equivalence and entanglement,
Phys. Rev. A \textbf{112}, 052426 (2025).

\bibitem{Hu2026AQT} M.-X. Hu, H.-L. Gong, B. Li, and M.-L. Hu,
Factorization Decay Behavior of the Bargmann Invariant and Its Use in Probing Quantum Criticality,
Adv. Quantum Technol. \textbf{9}, e70511 (2026).

\bibitem{SM} See Supplemental Material for detailed proofs and additional results. including Refs.~\cite{Specht1940,GarciaTener2012,Djokovic2007,Shapiro1979,Lambrou2009,Alpin2003,Shitov2025,BenantiDrensky2008}.

\bibitem{Specht1940} W. Specht,
Zur Theorie der Matrizen. II,
Jahresber. Deutsch. Math.-Verein. \textbf{50}, 19--23 (1940).

\bibitem{GarciaTener2012} S. R. Garcia and J. E. Tener,
Unitary equivalence of a matrix to its transpose,
J. Operator Theory \textbf{68}, 179 (2012).

\bibitem{Djokovic2007} D.~\v{Z}.~{\DJ}okovi\'c, 
Poincar\'e series of some pure and mixed trace algebras of two generic matrices,
J. Algebra \textbf{309}, 654 (2007).

\bibitem{Shapiro1979} H. M. Shapiro,
Unitary block diagonalization and the characteristic polynomial of a pencil generated by Hermitian matrices,
Ph.D. thesis, California Institute of Technology (1979).

\bibitem{Lambrou2009} M. S. Lambrou and W. E. Longstaff,
On the lengths of pairs of complex matrices of size six,
Bull. Aust. Math. Soc. \textbf{80}, 177--201 (2009).

\bibitem{Alpin2003} Yu. A. Al'pin and Kh. D. Ikramov,
On the unitary similarity of matrix families,
Math. Notes \textbf{74}, 772--782 (2003).

\bibitem{Shitov2025} Y. Shitov,
Remarks on generating families of matrix algebras of small orders,
Linear Algebra Appl. \textbf{708}, 458--462 (2025).

\bibitem{BenantiDrensky2008} F. Benanti and V. Drensky,
Defining relations of minimal degree of the trace algebra of $3\times3$ matrices,
J. Algebra \textbf{320}, 756 (2008).

\end{thebibliography}

\begin{thebibliography} {99}
	
	\bibitem{suppl-LiTan2025} M.-S. Li and Y.-X. Tan,
	Bargmann invariants for quantum imaginarity,
	Phys. Rev. A \textbf{111}, 022409 (2025).
	
	\bibitem{suppl-ChienWaldron2016} T. Y. Chien and S. Waldron,
	A characterization of projective unitary equivalence of finite frames and applications,
	SIAM J. Discrete Math. \textbf{30}, 976--994 (2016).
	
	\bibitem{suppl-Oszmaniec2024} M. Oszmaniec, D. J. Brod, and E. F. Galv\~ao,
	Measuring relational information between quantum states, and applications,
	New J. Phys. \textbf{26}, 013053 (2024).
	
	\bibitem{suppl-Specht1940} W. Specht, Zur Theorie der Matrizen. II,
	Jahresber. Deutsch. Math.-Verein.
	\textbf{50}, 19--23 (1940).
	
	\bibitem{suppl-LiWagnerZhang2026} M.-S. Li, R. Wagner, and L. Zhang,
	Multistate imaginarity and coherence in qubit systems,
	Phys. Rev. A \textbf{113}, 012428 (2026).
	
	
	\bibitem{suppl-GarciaTener2012} S. R. Garcia and J. E. Tener,
	Unitary equivalence of a matrix to its transpose,
	J. Operator Theory \textbf{68}, 179 (2012).
	
	\bibitem{suppl-BenantiDrensky2008} F. Benanti and V. Drensky,
	Defining relations of minimal degree of the trace algebra of $3\times3$ matrices,
	J. Algebra \textbf{320}, 756 (2008).
	
	
	\bibitem{suppl-Shapiro1979} H. M. Shapiro,
	Unitary block diagonalization and the characteristic polynomial of a pencil generated by Hermitian matrices,
	Ph.D. thesis, California Institute of Technology (1979).
	
	\bibitem{suppl-Alpin2003} Yu. A. Al'pin and Kh. D. Ikramov,
	On the unitary similarity of matrix families,
	Math. Notes \textbf{74}, 772--782 (2003).
	
	\bibitem{suppl-Djokovic2007} D. \v{Z}. {\DJ}okovi\'c,
	Poincar\'e series of some pure and mixed trace algebras of two generic matrices,
	J. Algebra \textbf{309}, 654 (2007).
	
	
	\bibitem{suppl-Lambrou2009} M. S. Lambrou and W. E. Longstaff,
	On the lengths of pairs of complex matrices of size six,
	Bull. Aust. Math. Soc. \textbf{80}, 177--201 (2009).
	
	\bibitem{suppl-Shitov2025} Y. Shitov,
	Remarks on generating families of matrix algebras of small orders,
	Linear Algebra Appl. \textbf{708}, 458--462 (2025).



\end{thebibliography}
\end{document}